\documentclass{article}
\usepackage[T1]{fontenc}

\usepackage{colm2024_conference}
\usepackage{footmisc}
\usepackage{booktabs}
\usepackage{graphicx}
\usepackage{fontawesome5}
\usepackage{lmodern}

\usepackage{amsmath,amssymb}
\usepackage{pifont}
\usepackage{colortbl}
\usepackage{caption}
\usepackage{tabularx}
\usepackage{xurl}
\usepackage{needspace}
\definecolor{scorebg}{HTML}{F4EAE0}
\definecolor{tablehead}{HTML}{F7EFE8}
\definecolor{rowalt}{HTML}{FAF8F5}
\definecolor{bestbg}{HTML}{E7F1ED}
\definecolor{cmGreen}{HTML}{2A7560}
\definecolor{xmRed}{HTML}{B44C3E}
\newcommand{\modelname}[2]{\raisebox{-0.18ex}{\includegraphics[width=1.05em,height=1.05em,keepaspectratio]{assets/model-logos/#1.png}}\hspace{0.35em}#2}
\newcommand{\cmark}{\textcolor{cmGreen}{\ding{51}}}
\newcommand{\xmark}{\textcolor{xmRed}{\ding{55}}}
\newcommand{\best}[1]{\cellcolor{bestbg}\textbf{\textcolor{cmGreen}{#1}}}
\newcommand{\pos}[1]{\textcolor{cmGreen}{#1}}
\newcommand{\negd}[1]{\textcolor{xmRed}{#1}}

\title{SWE-Unship: When Passing Tests Should Fail}
\author{%
  \textbf{Technical Report}\\[4pt]
  {\small\href{https://github.com/LQgdwind/swe-unship}{%
    \textcolor[HTML]{263849}{\raisebox{-0.15em}{\large\faGithub}\hspace{0.4em}%
    \textsf{github.com/LQgdwind/swe-unship}}}}%
}
\hypersetup{
  pdftitle={SWE-Unship: When Passing Tests Should Fail},
  pdfauthor={},
  pdfsubject={Technical Report}
}

\begin{document}
\maketitle

\begin{abstract}
Software maintenance often requires retiring a feature while preserving other capabilities that share its implementation.
A single revision may also introduce a new feature.
Benchmarks with a fixed specification offer limited evidence about how coding agents respond when users withdraw earlier requirements.
We introduce \mbox{SWE-Unship}, a benchmark of 160 tasks across 11 programming languages.
In 71 tasks, agents must selectively remove a specified feature.
In the other 89, they must remove one feature and implement another in the same revision.
Agents revise their own code with the conversation history intact, and a task succeeds only if every round passes.
We evaluate 13 models under Claude Code with four attempts per task.
Gemini 4 Neon leads on the full benchmark at 48.4\% Pass@1 and 61.3\% Pass@4.
On the 145 two-round tasks, mean Pass@1 is 43.2\% for removal alone and 29.7\% for joint removal and addition.
All 13 models show this ordering under both Claude Code and Codex.
Even after passing the initial request, agents under Claude Code fail 21.4\% of removal-only revisions and 27.3\% of joint revisions.
No model under Claude Code completes any of the 15 longer tasks spanning 6 to 24 rounds.

\end{abstract}
\par\smallskip
\noindent\begin{minipage}{\linewidth}
\captionsetup{type=figure}
\centering
\begingroup
\sffamily
\definecolor{uiInk}{HTML}{243343}
\definecolor{uiPass}{HTML}{286353}
\definecolor{uiFail}{HTML}{934539}
\definecolor{uiBlue}{HTML}{435F7A}
\begin{tikzpicture}[x=.25366pt,y=-.25366pt,inner sep=0pt,outer sep=0pt,
    text=uiInk,
    heading/.style={font=\bfseries\fontsize{8.1}{9}\selectfont},
    body/.style={font=\fontsize{7.8}{9}\selectfont},
    result/.style={font=\bfseries\fontsize{7.55}{8.5}\selectfont}]
  \node[anchor=north west] at (0,0) {\includegraphics[width=450pt]{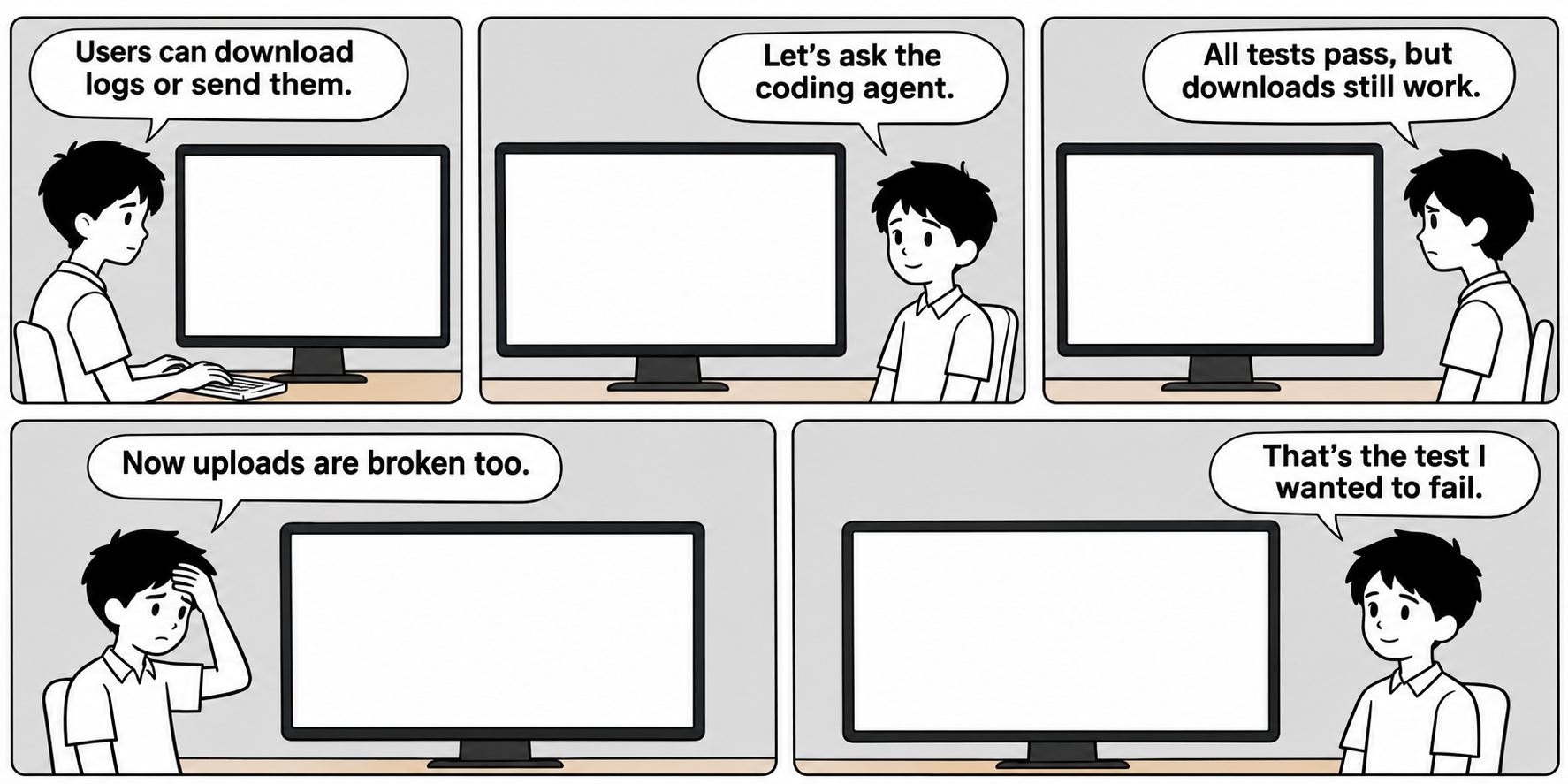}};
  \node[heading] at (354,211) {Bug report};
  \fill[uiBlue!10,rounded corners=1.4pt] (235,245) rectangle (473,294);
  \draw[uiBlue!55,rounded corners=1.4pt,line width=.4pt] (235,245) rectangle (473,294);
  \node[body] at (354,269) {Download logs};
  \fill[uiBlue,rounded corners=1.4pt] (235,308) rectangle (473,357);
  \node[body,text=white] at (354,332) {Send logs};
  \fill[uiBlue!10] (575,178) rectangle (942,228);
  \node[heading] at (758,203) {Change request};
  \node[body,anchor=west] at (596,259) {Remove downloads.};
  \node[body,anchor=west] at (596,306) {Keep uploads.};
  \node[body,anchor=west] at (596,353) {Add a copyable link.};
  \def\passing{Pass}
  \foreach \leftedge/\topedge/\wide/\high/\download/\upload/\copylink in {
      1208/178/343/208/Pass/Pass/Pass,
      333/607/449/213/Fail/Fail/Fail,
      969/605/463/218/Fail/Pass/Pass}{
    \begin{scope}[shift={(\leftedge,\topedge)}]
      \fill[uiBlue!10] (0,0) rectangle (\wide,.25*\high);
      \node[result,anchor=west] at (10,.125*\high) {Test};
      \node[result] at (.57*\wide,.125*\high) {Before};
      \node[result] at (.865*\wide,.125*\high) {After};
      \foreach \y/\test/\before/\after in {
          .375/{Download}/Pass/\download,
          .625/{Upload}/Pass/\upload,
          .875/{Copy link}/Fail/\copylink}{
        \node[body,anchor=west] at (10,\y*\high) {\test};
        \node[body] at (.57*\wide,\y*\high) {\before};
        \edef\verdict{\after}
        \ifx\verdict\passing\def\tone{uiPass}\else\def\tone{uiFail}\fi
        \node[result,text=\tone] at (.865*\wide,\y*\high) {\after};
      }
      \foreach \y in {.50,.75} \draw[uiInk!16,line width=.35pt] (10,\y*\high) -- (\wide-10,\y*\high);
    \end{scope}
  }
\end{tikzpicture}
\endgroup
\caption{\textbf{When is a failing test a sign of success?}
The three test panels illustrate alternative edits to the same Element Web workspace.
Adding link copying alone leaves local downloads enabled, while deleting the shared log collector also breaks uploads.
Only the final edit explicitly rejects downloads, preserves uploads, and lets users copy the report link.}
\label{fig:unship}
\end{minipage}
\par

\section{Introduction}
\label{sec:introduction}
Evaluation of coding agents has expanded from resolving individual repository issues to implementing sequences of interdependent changes~\citep{jimenez2024swebench,yang2024sweagent,deng2026swemilestone}.
As software evolves, maintainers may retire a feature while other interfaces still depend on its implementation~\citep{dig2006apievolution,xavier2017breakingchanges}.
In the Element Web example in~\autoref{fig:unship}, a user asks the agent to disable local log downloads, preserve report uploads, and add a way to copy the report link.
Removing the shared log collector breaks uploads, while adding link copying alone leaves downloads enabled.
The revision succeeds only if a previously passing download test now fails for the intended reason, uploads still work, and users can copy the link.

\Needspace{10\baselineskip}
Existing benchmarks leave two questions about feature removal open~(\autoref{tab:comparison}).
(1) \textbf{Selective removal of a working feature.}
Issue resolution and repository construction benchmarks typically fix the target behavior at the outset~\citep{openai2024sweverified,deng2025swebenchpro,huang2026deepswe,ding2026e2eswe,lu2026frontiercode}.
File deletion and dead-code cleanup benchmarks examine whether agents can eliminate code~\citep{ebrahimi2026deletion,yuan2026repoclean}.
Neither setting isolates the decision of which code to retain when a user withdraws one capability but still needs others that share its implementation.
(2) \textbf{Simultaneous removal and addition.}
Milestone and requirement changes can include both operations~\citep{deng2026swemilestone,shen2026evocodebench,huang2026sweshift}.
Such cases do not form a dedicated task family in which each revision specifies a feature to retire, a distinct feature to introduce, and a set of existing behaviors to preserve.

\begin{table}[htbp]
\centering
\small
\caption{Benchmark support for selective feature removal and joint addition and removal.
A checkmark denotes an explicit part of the benchmark design.
Removal probes target a behavior expected to pass a test before the edit and fail it for a specified reason afterward.
A dedicated add/remove task family requires a distinct addition and a specified removal in the same request, with explicit preservation requirements.}
\label{tab:comparison}
\setlength{\tabcolsep}{4pt}
\renewcommand{\arraystretch}{1.1}
\begin{tabularx}{\linewidth}{@{}>{\raggedright\arraybackslash}p{0.33\linewidth}*{5}{>{\centering\arraybackslash}X}@{}}
\toprule
\rowcolor{tablehead}
& \multicolumn{3}{c}{\textbf{(1) Selective removal}} & \multicolumn{2}{c}{\textbf{(2) Joint changes}} \\
\cmidrule(lr){2-4}\cmidrule(l){5-6}
\rowcolor{tablehead}
\textbf{Benchmark} & \shortstack{\textbf{Evolving}\\\textbf{requests}} & \shortstack{\textbf{Retained}\\\textbf{behavior}} & \shortstack{\textbf{Removal}\\\textbf{probes}} & \shortstack{\textbf{Requested}\\\textbf{behavior}} & \shortstack{\textbf{Dedicated}\\\textbf{add/remove}} \\
\midrule
SWE-bench Verified~\citep{openai2024sweverified} & \xmark & \cmark & \xmark & \cmark & \xmark \\
SWE-bench Pro~\citep{deng2025swebenchpro} & \xmark & \cmark & \xmark & \cmark & \xmark \\
DeepSWE~\citep{huang2026deepswe} & \xmark & \cmark & \xmark & \cmark & \xmark \\
E2E-SWE~\citep{ding2026e2eswe} & \xmark & \xmark & \xmark & \cmark & \xmark \\
SWE-Milestone~\citep{deng2026swemilestone} & \cmark & \cmark & \xmark & \cmark & \xmark \\
FrontierCode~\citep{lu2026frontiercode} & \xmark & \cmark & \xmark & \cmark & \xmark \\
\addlinespace
SWE-Shift~\citep{huang2026sweshift} & \cmark & \cmark & \xmark & \cmark & \xmark \\
CanItDelete~\citep{ebrahimi2026deletion} & \xmark & \xmark & \xmark & \xmark & \xmark \\
RepoClean~\citep{yuan2026repoclean} & \xmark & \cmark & \xmark & \cmark & \xmark \\
EvoCode-Bench~\citep{shen2026evocodebench} & \cmark & \cmark & \xmark & \cmark & \xmark \\
\midrule
\rowcolor{scorebg}
\textbf{SWE-Unship} & \cmark & \cmark & \cmark & \cmark & \cmark \\
\bottomrule
\end{tabularx}
\end{table}

To address these limitations, we propose \mbox{SWE-Unship}, a benchmark that asks coding agents to revise software they have already implemented.
Agents retain their working tree and conversation history as the requirements evolve.
Each final request identifies the public behavior to retire, specifies how the software should respond to formerly valid inputs, and defines which related operations must continue to work.
For compound requests, the agent must also implement a new capability in that same revision.
We construct tests for these obligations and require an attempt to pass every round, so a successful final edit cannot compensate for an earlier failure.

\Needspace{7\baselineskip}
In summary, our contributions are threefold.

(1) \textbf{Targeted feature removal.}
We construct 71 two-round tasks that isolate the removal of a specific capability from an agent's implementation~(\autoref{sec:benchmark}).
For example, one task requires the agent to prohibit indexed writes to strings while preserving Unicode reads, slicing, and indexed writes to arrays.
The preservation requirements make it possible to detect an overly broad edit that disables indexing altogether.

(2) \textbf{Joint feature removal and addition.}
We construct 89 tasks that require both operations in a single request~(\autoref{sec:construction}).
In 74 two-round tasks, we defer part of the original specification to the revision so that the agent must extend one part of the system while retiring another.
For example, the Helm task adds support for assembling stored hooks into a manifest while removing two file export flags from a separate command.
The remaining 15 tasks introduce the joint request after a sequence of dependent milestones, requiring the agent to preserve capabilities accumulated over earlier rounds.

(3) \textbf{Evaluation across models and harnesses.}
We compare 13 models under Claude Code and Codex and examine DeepSeek V4.1 Flash (1017) under six harnesses~(\autoref{sec:evaluation}).
Across all 31 model and harness configurations, two-round Pass@1 is lower when the revision combines removal with addition~(\autoref{sec:request-results}).
Under Claude Code, the mean drops from 43.2\% to 29.7\%, with differences in both initial implementation and revision success.
For DeepSeek V4.1 Flash (1017), Claude Code solves the most distinct tasks across four attempts (89), while DeepSeek-Harness solves the most tasks on all four attempts (35).

\Needspace{26\baselineskip}
\section{The SWE-Unship Benchmark}
\label{sec:benchmark}

\begin{figure}[!ht]
\centering
\begingroup
\definecolor{ovBlue}{HTML}{4A6A88}
\definecolor{ovIndigo}{HTML}{876E8C}
\definecolor{ovTeal}{HTML}{5B897B}
\definecolor{ovBerry}{HTML}{C67961}
\definecolor{ovInk}{HTML}{262B30}
\rmfamily
\begin{tikzpicture}[
  x=1pt,y=1pt,
  group/.style={align=center,text=white,inner sep=0pt,font=\bfseries\fontsize{7.55}{8.35}\selectfont},
  leaf/.style={align=center,text=ovInk,inner sep=0pt,font=\fontsize{7.1}{7.85}\selectfont},
  stat/.style={anchor=west,text=ovInk,inner sep=0pt,font=\fontsize{7.6}{8.5}\selectfont},
  chart/.style={stat,font=\bfseries\fontsize{9.45}{10}\selectfont},
  axis/.style={text=ovInk,inner sep=0pt,font=\fontsize{7.25}{8}\selectfont},
  value/.style={axis,font=\bfseries\fontsize{7.65}{8.6}\selectfont}
]
\begin{scope}[shift={(105,105)}]
  \def\originAngle{152}
  \foreach \lo/\hi/\hue in {
      0/48/ovBlue,48/89/ovIndigo,89/132/ovTeal,132/160/ovBerry}{
    \pgfmathsetmacro{\aStart}{\originAngle-\lo*(360/160)}
    \pgfmathsetmacro{\aEnd}{\originAngle-\hi*(360/160)}
    \path[fill=\hue,draw=white,line width=1.25pt]
      (\aStart:64pt) arc (\aStart:\aEnd:64pt) --
      (\aEnd:27pt) arc (\aEnd:\aStart:27pt) -- cycle;
  }
  \foreach \lo/\hi/\hue/\tint/\radius/\adjust/\area in {
      0/24/ovBlue/23/83/0/{Languages\\\& compilers},
      24/48/ovBlue/34/83/0/{Developer\\tools},
      48/73/ovIndigo/23/84/0/{Data\\processing},
      73/89/ovIndigo/33/83/0/{Math \&\\modeling},
      89/107/ovTeal/21/84/1/{Networking\\\& integration},
      107/115/ovTeal/33/86/0/{\scalebox{.86}[1]{Security}\\\scalebox{.83}[1]{\& privacy}},
      115/132/ovTeal/22/84/0/{Storage\\\& queries},
      132/148/ovBerry/32/84/0/{App\\frameworks},
      148/160/ovBerry/20/84/0/{User\\workflows}}{
    \pgfmathsetmacro{\aStart}{\originAngle-\lo*(360/160)}
    \pgfmathsetmacro{\aEnd}{\originAngle-\hi*(360/160)}
    \pgfmathsetmacro{\aMid}{(\aStart+\aEnd)/2+\adjust}
    \pgfmathtruncatemacro{\areaCount}{\hi-\lo}
    \path[fill=\hue!\tint,draw=white,line width=1.1pt]
      (\aStart:105pt) arc (\aStart:\aEnd:105pt) --
      (\aEnd:64pt) arc (\aEnd:\aStart:64pt) -- cycle;
    \node[leaf] at (\aMid:\radius pt) {\area\\\textbf{\areaCount}};
  }
  \node[text=ovInk,font=\bfseries\fontsize{10.7}{11}\selectfont] at (0,4.8) {\resizebox{46pt}{!}{SWE-Unship}};
  \node[text=ovInk,font=\fontsize{8.1}{9}\selectfont] at (0,-6.7) {160 tasks};
  \node[group] at (-6,43) {Programming\\\& developer tools\\48};
  \node[group] at (45,-2) {Data \&\\\scalebox{.74}[1]{computation}\\41};
  \node[group] at (-6,-43) {Systems \&\\infrastructure\\43};
  \node[group] at (-45,1) {Apps \&\\\scalebox{.82}[1]{frameworks}\\28};
\end{scope}
\draw[ovInk!20,line width=.45pt] (219,106) -- (451,106);
\draw[ovInk!20,line width=.45pt] (337,116) -- (337,208) (337,2) -- (337,96);
\node[chart] at (220,201) {Programming language};
\foreach \yy/\langname/\n in {
    185/Python/64,
    174/Go/32,
    163/TypeScript/16,
    152/PHP/11,
    141/C++/9,
    130/Rust/9,
    119/Other/19}{
  \node[stat,anchor=east] at (257,\yy) {\langname};
  \fill[ovBlue!84] (262,\yy-3.55) rectangle (262+.85*\n,\yy+3.55);
  \node[value,anchor=west] at (265+.85*\n,\yy) {\n};
}
\draw[ovInk!55,line width=.5pt] (262,114)--(262,190);
\node[chart] at (347,201) {Final request type};
\begin{scope}[shift={(398,162)}]
  \foreach \start/\stop/\hue/\n in {90/-69.75/ovIndigo/71,-69.75/-270/ovTeal/89}{
    \path[fill=\hue!90,draw=white,line width=1pt]
      (\start:28pt) arc (\start:\stop:28pt) -- (\stop:12pt) arc (\stop:\start:12pt) -- cycle;
    \node[value,text=white] at ({(\start+\stop)/2}:20pt) {\n};
  }
\end{scope}
\foreach \x/\y/\hue/\desc in {345/119/ovTeal/{Add + remove},403/119/ovIndigo/{Remove only}}{
  \fill[\hue!90] (\x,\y-2.5) rectangle (\x+5,\y+2.5);
  \node[axis,anchor=west] at (\x+7,\y) {\desc};
}
\node[chart] at (220,94) {Tests by transition};
\foreach \xx/\labeltext/\tone/\num/\txt in {
  238/P2F/ovBerry/1117/{1,117},
  275/P2P/ovBlue/1613/{1,613},
  312/F2P/ovTeal/2052/{2,052}}{
  \fill[\tone!82] (\xx-11,20) rectangle (\xx+11,20+.026*\num);
  \node[value] at (\xx,26+.026*\num) {\txt};
  \node[axis] at (\xx,10) {\labeltext};
}
\draw[ovInk!55,line width=.5pt] (220,20)--(330,20);
\node[chart] at (347,94) {Tests per task};
\foreach \i/\n in {0/23,1/66,2/48,3/12,4/9,5/2}{
  \fill[ovIndigo!79] (348+16.5*\i,20) rectangle (363.8+16.5*\i,20+.81*\n);
  \node[value] at (356+16.5*\i,26+.81*\n) {\n};
}
\draw[ovInk!55,line width=.5pt] (348,20)--(447,20);
\foreach \i/\n in {0/10,1/20,2/30,3/40,4/50,5/60,6/70}{
  \draw[ovInk!55,line width=.45pt] (348+16.5*\i,20)--++(0,-2.5);
  \node[axis] at (348+16.5*\i,10) {\n};
}
\end{tikzpicture}
\endgroup
\caption{SWE-Unship task composition.
The rings show domains and functional areas.
The upper charts show language and final request type.
\emph{Other} includes JavaScript (7), Java (7), C (3), C\# (1), and Swift (1).
The lower charts cover 4,782 transition tests, excluding upstream tests.
Histogram labels give task counts in bins of ten tests.}
\label{fig:overview}
\end{figure}
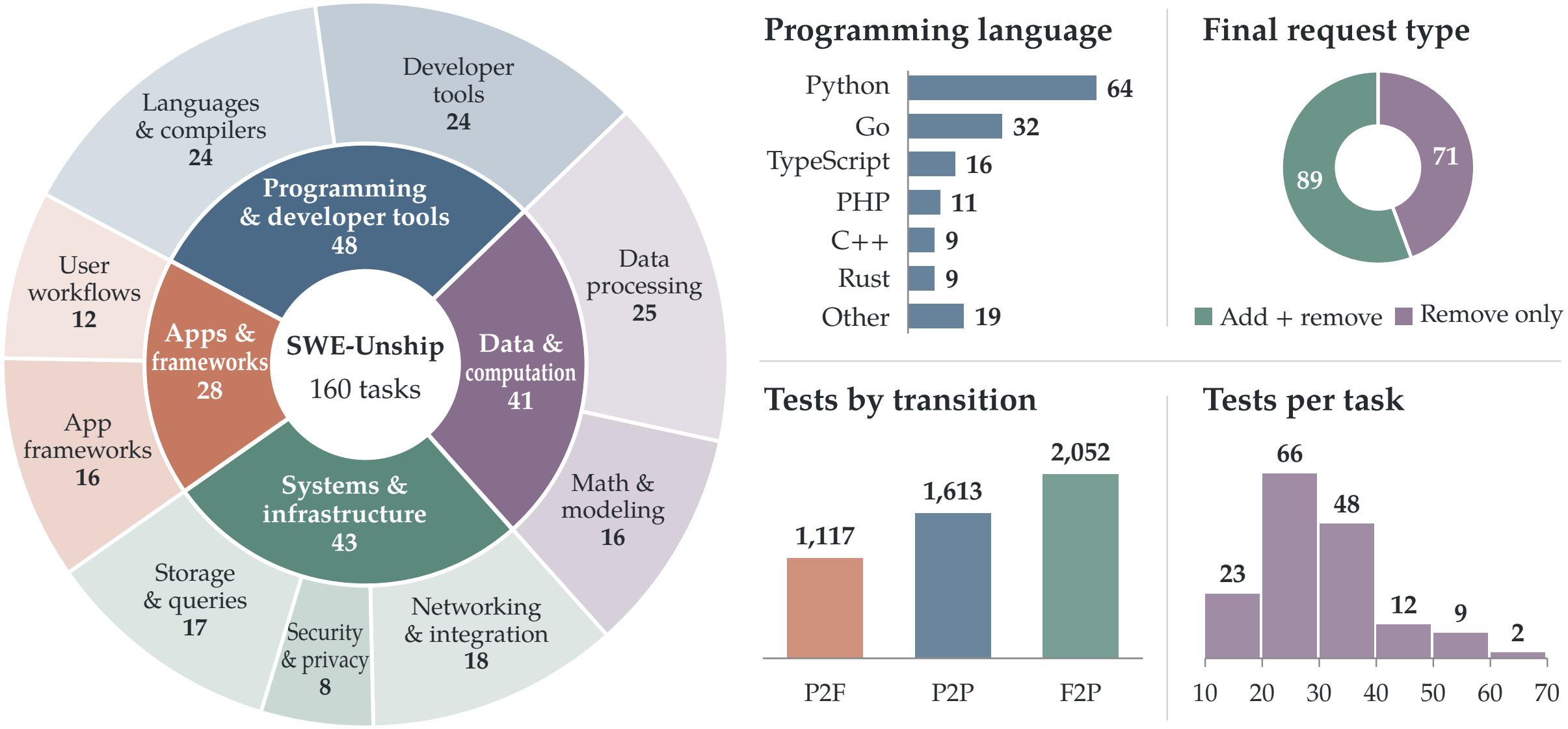

SWE-Unship evaluates whether a coding agent can retire targeted software behavior while preserving adjacent functionality and implementing requested additions within its own evolving workspace.
Figure~\ref{fig:overview} groups the 160 tasks into four software domains and nine functional areas.
The tasks span 11 programming languages.
We use the implementation language recorded for each task, falling back to the repository's primary language for the 30 unlabeled tasks.
We used \mbox{GPT-6-Luna} to classify each initial request by its primary functional area and engineering goal, then reviewed the assignments for consistency.
Each task counts once, so distinct sequences that share an initial request contribute separately to the same category.
Programming and developer tools account for 48 tasks, followed by systems and infrastructure (43), data and computation (41), and applications and frameworks (28).
The initial requests comprise 135 feature enhancements (84.4\%), 23 bug fixes (14.4\%), one dependency upgrade (0.6\%), and one performance optimization (0.6\%).

\subsection{Task Formulation}

A SWE-Unship task comprises a pinned repository environment, an ordered sequence of user requests, and stage-specific hidden verifiers.
At round $i$, the agent receives public instruction $u_i$ and edits its prior workspace $W_{i-1}$ to produce updated workspace $W_i$.
Round $1$ begins from the repository's initial commit and dependency image, while every subsequent round inherits the exact file tree and conversation history produced by the agent in earlier rounds.
Reference implementations support construction checks and controlled diagnostic runs; primary evaluations follow the agent's own code.

Each user request modifies the set of active behavioral requirements governing the repository.
Denoting the active requirement set after round $i-1$ by $\mathcal{C}_{i-1}$, the behaviors explicitly retired at round $i$ by $\mathcal{D}_i$, and the newly introduced behaviors by $\mathcal{A}_i$, the updated requirement set satisfies
\begin{equation}
\mathcal{C}_i = (\mathcal{C}_{i-1} \setminus \mathcal{D}_i) \cup \mathcal{A}_i.
\label{eq:active-contract}
\end{equation}
We call round $i$ a \emph{removal stage} when $\mathcal{D}_i \neq \emptyset$ in Eq.~\eqref{eq:active-contract}.
Behaviors in $\mathcal{D}_i$ must cease operating, newly requested rejection rules or features in $\mathcal{A}_i$ must take effect, and all remaining prior behaviors in $\mathcal{C}_{i-1} \setminus \mathcal{D}_i$ must continue functioning correctly.
Each removal request names the affected public entry points, specifies the expected error or replacement behavior for retired inputs, and identifies neighboring capabilities that must remain available.

\Needspace{8\baselineskip}
\subsection{Interaction Horizons and Request Composition}

SWE-Unship organizes tasks along two interaction horizons and three request types to reflect diverse software maintenance workflows.
Two-round tasks establish functionality in round $1$ and revise that implementation in round $2$.
In the removal-only two-round design, round $1$ asks the agent to complete a full feature implementation, and round $2$ retires a coherent subset of that feature ($\mathcal{D}_2 \neq \emptyset$).
In the compound two-round design, an explicit phase plan defers designated source requirements from round $1$ into round $2$, so that the second request simultaneously introduces new functionality and retires an existing capability.

In multi-round tasks, the removal stage follows a sequence of interdependent development milestones.
The agent first implements a sequence of milestone stages serialized in topological order from a repository's development directed acyclic graph (DAG).
The final request retires functionality introduced or refined earlier in the trajectory while adding a new capability and preserving other features accumulated across milestones.
The dependency order ensures that each prerequisite appears before the milestone that uses it.

Across these horizons, individual rounds instantiate addition requests ($\mathcal{D}_i = \emptyset, \mathcal{A}_i \neq \emptyset$), standalone removal requests ($\mathcal{D}_i \neq \emptyset, \mathcal{A}_i$ restricted to rejection handling), and compound requests that pair feature retirement with substantive new capabilities.
Of the 160 final requests, 71 (44.4\%) require removal alone and 89 (55.6\%) pair removal with a new capability (Figure~\ref{fig:overview}).

\subsection{Representative Tasks}

\textbf{Helm.}
In round $1$, the agent unifies manifest streams for template rendering and dry-run installations.
Round $2$ combines three instructions.
\textbf{Remove} the \texttt{-{}-output-dir} and \texttt{-{}-release-name} flags from \mbox{\texttt{helm template}} so that either flag triggers a standard command error before any files are written.
\textbf{Preserve} rendering to standard output, positional release names, custom resource definition inclusion, exact-path template selection, and the shared output-directory APIs.
\textbf{Add} deferred manifest assembly to \mbox{\texttt{helm get manifest}} so that each stored hook appears exactly once in the requested order.

The command and the public action-layer APIs share the same file-writing routines.
Deleting those routines would break programs that still rely on them.
The agent can instead reject the retired flags during argument parsing and leave the shared routines intact.

\textbf{Ripgrep.}
The final request in the 13-round task (C005) revises \texttt{GitignoreBuilder}.
The agent must change the default parser to reject unclosed character classes, retain permissive parsing through an opt-in method, and add an API that matches a literal basename even when it contains wildcard characters.
To succeed, the edit must preserve valid glob matching, rule precedence, directory traversal, negation, alternation, and ignore-file loading established in earlier rounds.

\subsection{Dataset Composition}

\noindent
\begin{minipage}[t]{0.51\linewidth}
\vspace{0pt}
In the 145 two-round tasks (Table~\ref{tab:inventory}), agents revise the code they wrote in the first round.
The 15 longer tasks span seven repositories and require 6 to 24 rounds each.
Seven use a full milestone graph and eight use a subgraph containing all prerequisites of the selected milestones.
Together, they comprise 168 development rounds and 15 final removal rounds.
\end{minipage}\hfill
\begin{minipage}[t]{0.455\linewidth}
\vspace{0pt}
\centering
\small
\captionsetup{type=table,font=small,skip=5pt}
\caption{Final requests by task length.
Compound requests both add and remove features.}
\label{tab:inventory}
\setlength{\tabcolsep}{3pt}
\renewcommand{\arraystretch}{1.1}
\begin{tabularx}{\linewidth}{@{}Xrrr@{}}
\toprule
\rowcolor{tablehead}
\textbf{Rounds} & \textbf{Removal only} & \textbf{Compound} & \textbf{Total} \\
\midrule
2 & 71 & 74 & 145 \\
\rowcolor{rowalt}
6--24 & 0 & 15 & 15 \\
\midrule
\rowcolor{scorebg}
\textbf{Total} & \textbf{71} & \textbf{89} & \textbf{160} \\
\bottomrule
\end{tabularx}
\end{minipage}\par

\section{Task Construction Pipeline}
\label{sec:construction}

\begin{figure}[!ht]
\centering
\input{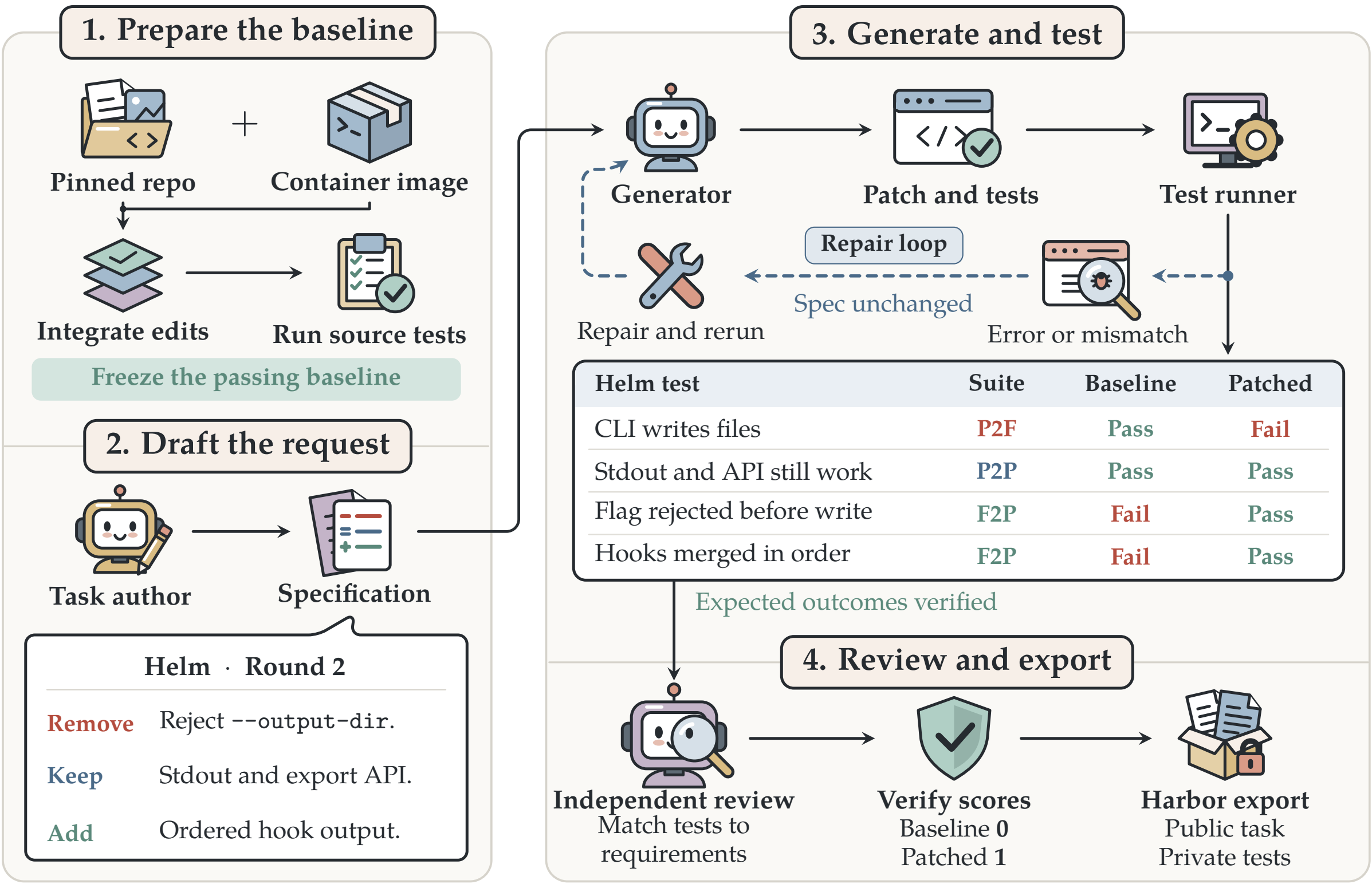}
\caption{SWE-Unship task construction illustrated with Helm.
The request retires \texttt{-{}-output-dir} in \texttt{helm template} and adds ordered hook assembly to \texttt{helm get manifest}.
Execution errors and unexpected outcomes trigger bounded repairs (dashed arrows).}
\label{fig:construction-pipeline}
\end{figure}

Constructing a reliable feature-removal task requires grounding the retired capability in working repository code and designing executable checks that separate clean withdrawal from collateral damage.
As shown in Figure~\ref{fig:construction-pipeline}, our four-stage pipeline progresses from baseline state preparation through structured specification authoring, test and reference synthesis, and fresh-context review before export.

\Needspace{36\baselineskip}

\subsection{Source Grounding and Baseline Preparation}

We construct the 145 two-round tasks by adapting requests from three benchmarks.
E2E-SWE~\citep{ding2026e2eswe} contributes 91 tasks in which agents build a codebase from an empty workspace.
DeepSWE~\citep{huang2026deepswe} contributes 39 engineering tasks in existing repositories, and SWEeper-Bench~\citep{yao2026sweeper} contributes 15 tasks involving bug discovery and repair in web applications.
For the 15 longer tasks, we adapt seven full milestone graphs and eight dependency-closed subgraphs from SWE-Milestone~\citep{deng2026swemilestone}.
For each task, we design a final request that retires selected behavior and write tests for the revised requirements.

Before drafting the revision, we freeze a reference workspace that satisfies all requirements active at that point.
For two-round tasks, this workspace contains the reference implementation of the first request.
For multi-round tasks, we serialize the selected milestone graph in dependency order, integrate the reference patches stage by stage, resolve merge conflicts, and align test fixtures with their stage-specific versions.
We record which capabilities earlier milestones superseded so that the final removal request targets behavior that remains active.
We draft the request only after the integrated baseline passes the full set of applicable tests in its container.

\subsection{Structured Specification Authoring}

Using the verified baseline, we draft a four-part removal specification grounded in the public interfaces of the repository.
First, the task motivation frames a realistic engineering reason for retiring a specific feature.
Second, the requirement delta enumerates the exact pre-change behaviors to withdraw, the post-change error or replacement responses, and at least six behaviorally distinct historical scenarios affected by the change.
Third, the scope component specifies adjacent capabilities that must remain intact for standalone removals, or defines both preservation rules and newly added capabilities for compound tasks.
Fourth, the API specification consolidates public entry points, input signatures, return values, and error conditions.
For compound two-round tasks, an accompanying phase plan partitions the original source specification so that deferred capabilities are cleanly assigned to round $2$ alongside the removal.

\Needspace{12\baselineskip}
\subsection{Executable Tests and Reference Implementation}

From the authored specification, the pipeline synthesizes a reference code edit, supporting fixtures, and three complementary test groups executed in the repository's native test runner.
Pass-to-fail (P2F) probes exercise the targeted feature and must pass on the baseline and fail for the intended behavioral reason after the change.
Fail-to-pass (F2P) checks cover the required rejection behavior and any requested additions.
They must fail on the baseline and pass after the change.
We tag assertions for additions separately to support operation-level scoring.
Pass-to-pass (P2P) preservation checks, combined with retained source test suites, verify neighboring functionality and shared internal APIs across both states.

We target at least six P2F and six F2P scenarios per task, covering distinct behavioral branches or input classes, and include P2P checks for shared code paths.
The released suites contain at least six P2F tests per task and at least six F2P tests for 159 of the 160 tasks.
The \texttt{happy-dom} task has five F2P tests, one for each retired method.
Among two-round tasks, the median number of P2F tests is six for both removal-only and compound requests.
The median number of F2P tests rises from nine for removal alone to 14 when the request also introduces a feature.
These counts include checks for rejection behavior in both groups.
Following test-oracle design principles~\citep{barr2015oracle}, assertions target observable public behavior so that any compliant agent implementation passes regardless of private refactoring choices.
If a removal request supersedes an assertion from an earlier round, we require an explicit justification and verify the corresponding pass-to-fail transition on the reference workspaces.
The controller runs each group independently on both reference workspaces.
It distinguishes behavioral failures from compilation errors, import errors, missing tests, collection failures, container errors, and timeouts.

\subsection{Repair, Critical Review, and Export}

Execution errors and mismatches between tests and expected behavior trigger a bounded repair loop.
We revise the tests or reference patch while keeping the specification fixed.
Once both workspaces produce the expected results, a model reviews the specification, reference diff, and tests in a fresh context.
It checks that every public requirement has an executable assertion and that every assertion follows from a public requirement.
Any change to the specification, fixtures, or assertions invalidates the review receipt and requires new tests on both workspaces and an independent review.

Before export, the removal verifier must reject the unmodified baseline and award full credit to the patched reference workspace.
Harbor packages separate public instructions and container environments from private tests, reference patches, and audit metadata.
Each task records hashes of the upstream revision, container image, baseline, specification, tests, and review receipt.

\subsection{Checking Feature Removal and Preservation}
\label{sec:transition-audit}

The native evaluator scores each round.
For a more detailed diagnosis, we define a separate check that compares the agent's workspaces immediately before and after the edit.
For removal stage $i$ of task $t$, the joint audit succeeds when all applicable checks pass.
\begin{equation}
J_{t,i}=V_{t,i}R_{t,i}P_{t,i}A_{t,i}.
\label{eq:joint-success}
\end{equation}
The binary indicators represent valid execution ($V$), withdrawal and rejection of the retired behavior ($R$), preservation of neighboring behavior ($P$), and implementation of requested additions ($A$).
An inapplicable requirement contributes one.
A historical probe counts toward $R$ only if it passes before the edit and fails for the intended reason afterward.

\newcommand{\reportplot}[2]{%
  \par\addvspace{6pt}\noindent
  \begin{minipage}{\linewidth}
    \captionsetup{type=figure}
    \centering
    \includegraphics[width=\linewidth]{figures/evaluation/#1.pdf}
    \captionsetup{font=small,skip=4pt}
    \caption{#2}\label{fig:#1}
  \end{minipage}\par\addvspace{6pt}%
}

\section{Evaluation}
\label{sec:evaluation}

We evaluate 13 models under Claude Code (CC) 2.1.110 on the 145 two-round and 15 multi-round tasks.
Section~\ref{sec:transition-audit} describes the separate audit of individual behaviors.

\paragraph{Scoring.}
We schedule four attempts per task under CC.
An attempt earns one point only if the native evaluator confirms success in every required round.
All other attempts, including timeouts, score zero.
For each task, Pass@$k$ is the fraction of subsets of $k$ attempts containing at least one success.
We average over all 160 tasks unless we specify a subset.
For example, a task solved exactly once contributes 50\% to Pass@2 and 75\% to Pass@3.
Pass@4 requires at least one successful attempt, whereas Pass$^{4}$ requires all four to succeed.

\paragraph{Counting successes.}
For each task, we count attempts that pass every round.
Passing the first round in one attempt and the revision in another earns no credit.
We use the same rule for each request type and harness.

\clearpage
\subsection{Main Results with Claude Code}
\label{sec:main-results}
\subsubsection{Performance Across Attempt Budgets}

Gemini 4 Neon and GPT-6.2 Astra achieve similar Pass@1 scores, with 310 and 308 successful attempts, respectively (Table~\ref{tab:main-results}).
Gemini solves 98 distinct tasks across four attempts, compared with 87 for Astra.
The ordering reverses for Pass$^{4}$.
Astra solves 67 tasks on all four attempts (41.9\%), compared with 63 for Gemini (39.4\%).

\begin{table}[!htbp]
\centering
\caption{Claude Code results on all 160 SWE-Unship tasks (\%).
Pass@4 requires at least one success and Pass$^{4}$ requires four.
Bold marks the highest reported score in each column.}
\label{tab:main-results}
\small
\setlength{\tabcolsep}{4pt}
\renewcommand{\arraystretch}{1.20}
\begin{tabularx}{\linewidth}{@{}l*{5}{>{\centering\arraybackslash}X}@{}}
\toprule
\rowcolor{tablehead}
\textbf{Model} & \textbf{Pass@1} & \textbf{Pass@2} & \textbf{Pass@3} & \textbf{Pass@4} & \textbf{Pass$^{4}$} \\
\midrule
\modelname{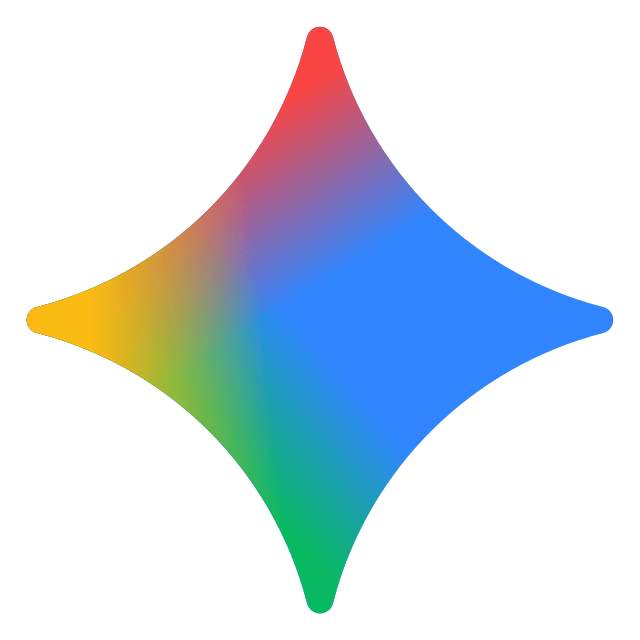}{Gemini 4 Neon} & \best{48.4} & \best{54.6} & \best{58.6} & \best{61.3} & 39.4 \\
\rowcolor{rowalt}
\modelname{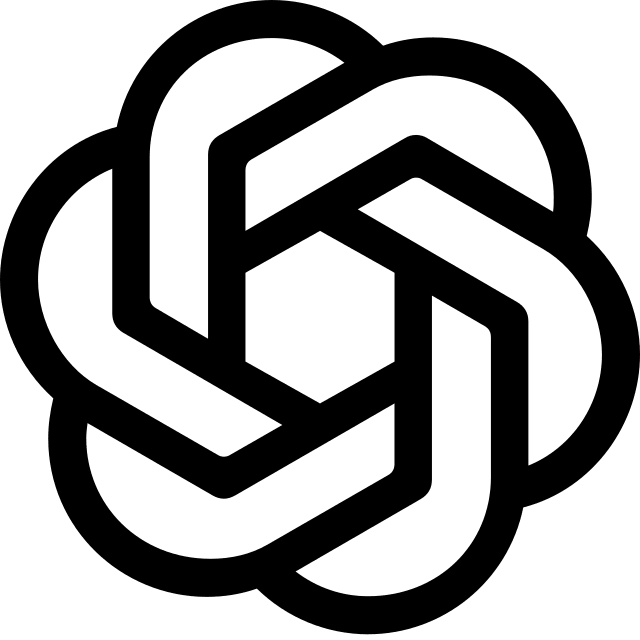}{GPT-6.2 Astra} & 48.1 & 51.7 & 53.4 & 54.4 & \best{41.9} \\
\modelname{openai}{GPT-6.2 Sol} & 43.9 & 48.6 & 51.1 & 53.1 & 35.0 \\
\rowcolor{rowalt}
\modelname{openai}{GPT-6.1 Sol} & 43.8 & 49.7 & 52.2 & 53.1 & 32.5 \\
\modelname{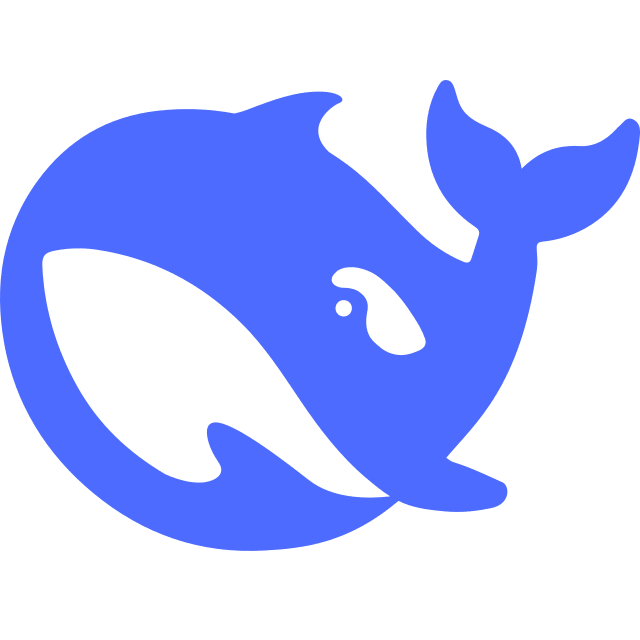}{DeepSeek V4.1 Flash (1017)} & 36.7 & 46.9 & 52.2 & 55.6 & 18.8 \\
\rowcolor{rowalt}
\modelname{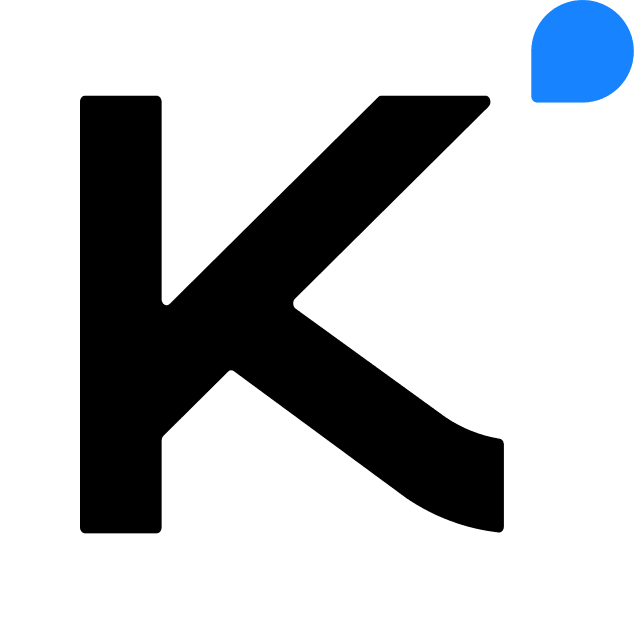}{Kimi K3.1 Pro} & 32.0 & 41.0 & 45.6 & 48.1 & 16.3 \\
\modelname{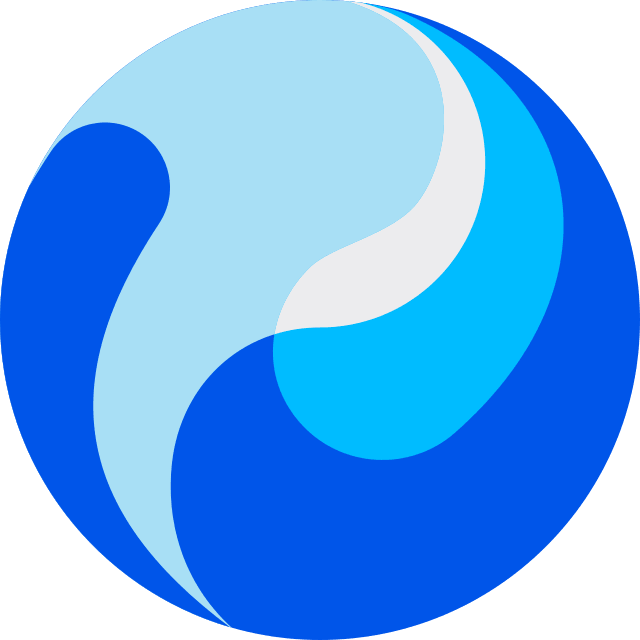}{Hunyuan 4} & 30.0 & 38.8 & 43.6 & 46.9 & 15.0 \\
\rowcolor{rowalt}
\modelname{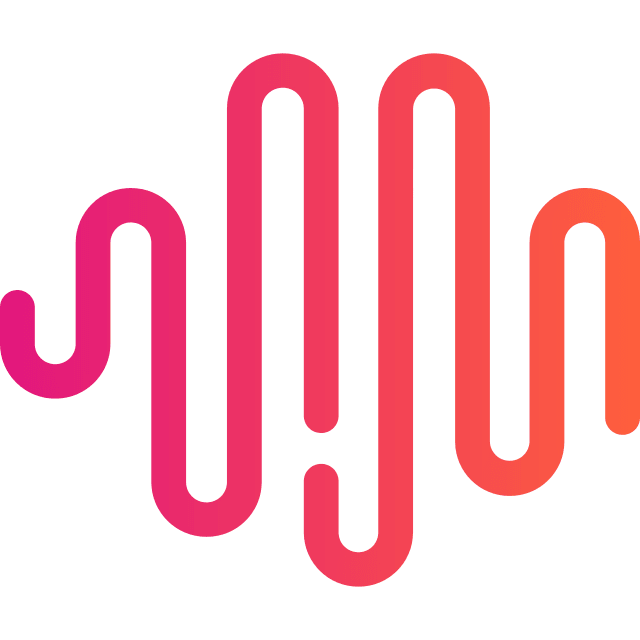}{MiniMax M4} & 29.5 & 39.7 & 45.0 & 48.1 & 11.9 \\
\modelname{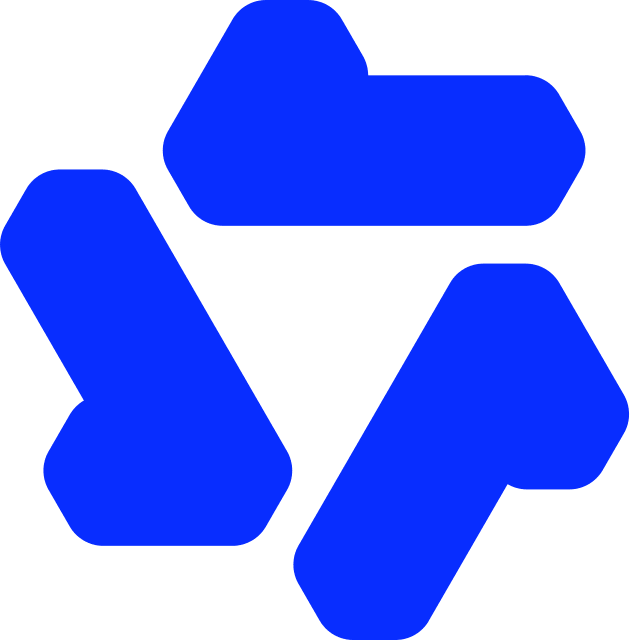}{Qwen 4 Max} & 26.3 & 34.5 & 39.8 & 43.8 & 13.8 \\
\rowcolor{rowalt}
\modelname{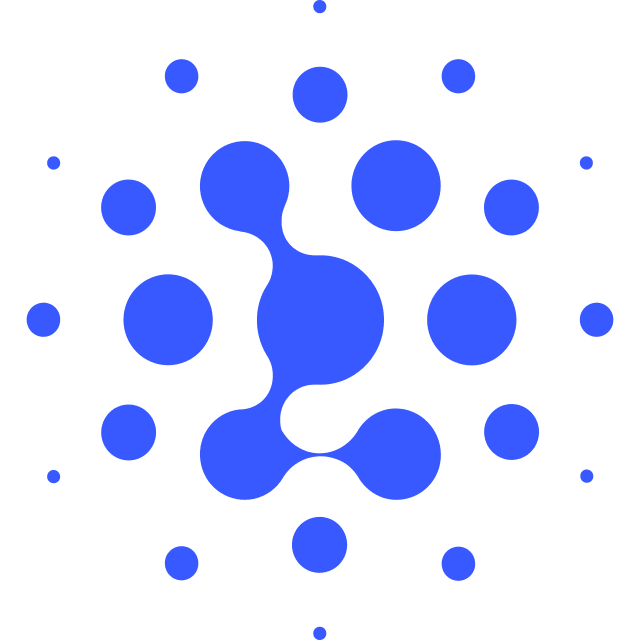}{GLM-5.4} & 24.7 & 33.2 & 38.4 & 41.9 & 11.3 \\
\modelname{minimax-color}{MiniMax M3.1 Flash} & 21.7 & 28.3 & 31.7 & 34.4 & 9.4 \\
\rowcolor{rowalt}
\modelname{zhipu-color}{GLM-5.3-Flash} & 21.6 & 26.6 & 29.5 & 31.9 & 13.1 \\
\modelname{hunyuan-color}{Hunyuan 4 Flash} & 20.9 & 27.7 & 31.4 & 33.8 & 9.4 \\
\bottomrule
\end{tabularx}
\end{table}

\reportplot{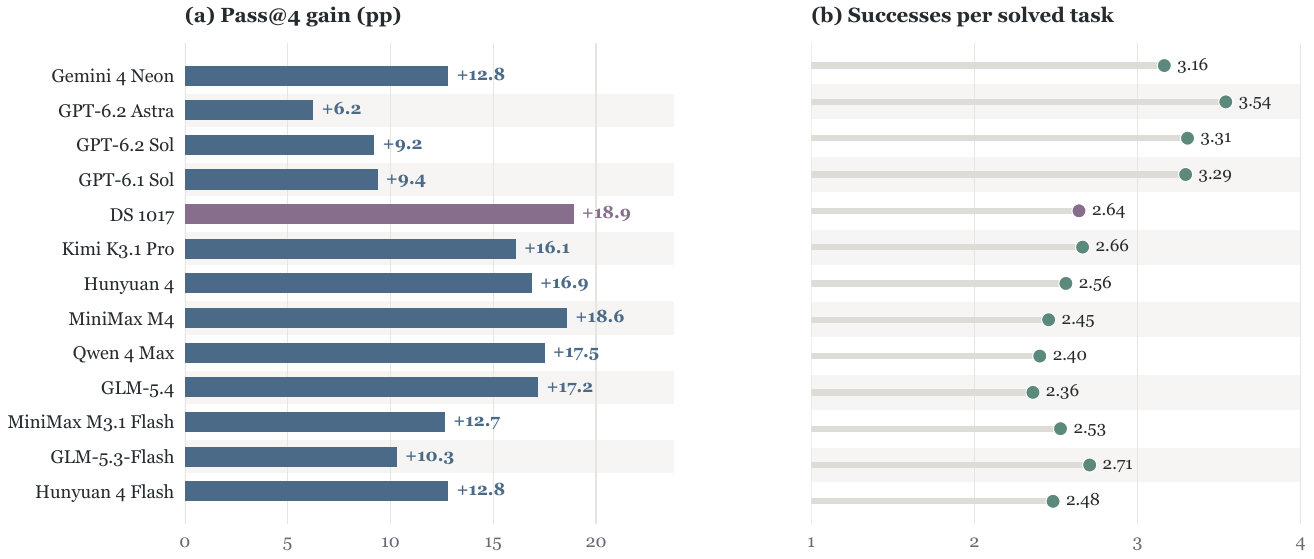}{Tasks solved across four attempts under Claude Code.
Panel (a) shows Pass@4 minus Pass@1 in percentage points.
Panel (b) averages the number of successful attempts over tasks solved at least once.
Purple highlights DeepSeek V4.1 Flash (1017), labeled DS 1017 in the figures.}

\paragraph{Which models benefit most from additional attempts?}
DeepSeek V4.1 Flash (1017) ranks fifth on Pass@1 and second on Pass@4.
It gains 18.9 percentage points and solves 89 tasks, two more than Astra (Figure~\ref{fig:retry-coverage}).
Astra gains only 6.3 points because its successes are concentrated on tasks it solves repeatedly.
On tasks solved at least once, Astra succeeds an average of 3.54 times, compared with 2.64 for DeepSeek V4.1 Flash (1017).
DeepSeek V4.1 Flash (1017) solves 22 tasks exactly once and Astra only six.
As a result, Astra still leads at Pass@3 (53.4\% versus 52.2\%), but the ordering reverses with the fourth attempt.

\clearpage
\subsubsection{Selective Removal and Joint Feature Changes}
\label{sec:request-results}

How often do agents complete a revision that both retires a feature and introduces another?
We compare the 71 removal-only tasks with the 74 compound tasks that also span two rounds.
Both groups require the agent to revise its own implementation and preserve neighboring functionality.
A trial succeeds only when the same attempt passes both rounds.

\begin{table}[!htbp]
\centering
\caption{Two-round results under Claude Code (\%).
R denotes removal only and C denotes removal with addition.
The last two columns report revision failures among attempts that pass the initial request.
The pooled row weights each task equally for Pass@$k$ and Pass$^4$ and each initial success equally for $F_2\mid P_1$.}
\label{tab:request-results}
\small
\setlength{\tabcolsep}{2.8pt}
\renewcommand{\arraystretch}{1.13}
\begin{tabularx}{\linewidth}{@{}l*{8}{>{\centering\arraybackslash}X}@{}}
\toprule
\rowcolor{tablehead}
& \multicolumn{2}{c}{\textbf{Pass@1}} & \multicolumn{2}{c}{\textbf{Pass@4}} & \multicolumn{2}{c}{\textbf{Pass$^4$}} & \multicolumn{2}{c}{$F_2\mid P_1$} \\
\cmidrule(lr){2-3}\cmidrule(lr){4-5}\cmidrule(lr){6-7}\cmidrule(l){8-9}
\rowcolor{tablehead}
\textbf{Model} & \textbf{R} & \textbf{C} & \textbf{R} & \textbf{C} & \textbf{R} & \textbf{C} & \textbf{R} & \textbf{C} \\
\midrule
\modelname{gemini-color}{Gemini 4 Neon} & \best{57.4} & 49.7 & 70.4 & \best{64.9} & \best{46.5} & 40.5 & 16.0 & \best{19.7} \\
\rowcolor{rowalt}
\modelname{openai}{GPT-6.2 Astra} & 54.2 & \best{52.0} & 60.6 & 59.5 & \best{46.5} & \best{45.9} & 15.4 & 20.6 \\
\modelname{openai}{GPT-6.2 Sol} & 49.6 & 47.3 & 64.8 & 52.7 & 35.2 & 41.9 & 15.6 & 24.7 \\
\rowcolor{rowalt}
\modelname{openai}{GPT-6.1 Sol} & 50.4 & 46.3 & 62.0 & 55.4 & 36.6 & 35.1 & \best{14.9} & 20.8 \\
\modelname{deepseek-color}{DeepSeek V4.1 Flash (1017)} & 50.0 & 31.4 & \best{71.8} & 51.4 & 28.2 & 13.5 & 18.9 & 28.5 \\
\rowcolor{rowalt}
\modelname{kimi-color}{Kimi K3.1 Pro} & 50.7 & 20.6 & 69.0 & 37.8 & 28.2 & 8.1 & 18.2 & 36.5 \\
\modelname{hunyuan-color}{Hunyuan 4} & 39.8 & 26.7 & 54.9 & 48.6 & 23.9 & 9.5 & 27.6 & 30.1 \\
\rowcolor{rowalt}
\modelname{minimax-color}{MiniMax M4} & 41.5 & 24.0 & 64.8 & 41.9 & 15.5 & 10.8 & 27.2 & 38.3 \\
\modelname{qwen-color}{Qwen 4 Max} & 35.9 & 22.3 & 56.3 & 40.5 & 21.1 & 9.5 & 26.6 & 36.5 \\
\rowcolor{rowalt}
\modelname{zhipu-color}{GLM-5.4} & 33.8 & 20.9 & 50.7 & 41.9 & 18.3 & 6.8 & 31.9 & 29.5 \\
\modelname{minimax-color}{MiniMax M3.1 Flash} & 34.5 & 13.9 & 52.1 & 24.3 & 16.9 & 4.1 & 21.6 & 22.6 \\
\rowcolor{rowalt}
\modelname{zhipu-color}{GLM-5.3-Flash} & 31.3 & 16.6 & 43.7 & 27.0 & 18.3 & 10.8 & 25.2 & 29.0 \\
\modelname{hunyuan-color}{Hunyuan 4 Flash} & 32.7 & 13.9 & 50.7 & 24.3 & 15.5 & 5.4 & 26.8 & 37.9 \\
\midrule
\rowcolor{scorebg}
\textbf{Pooled} & \textbf{43.2} & \textbf{29.7} & \textbf{59.4} & \textbf{43.9} & \textbf{27.0} & \textbf{18.6} & \textbf{21.4} & \textbf{27.3} \\
\bottomrule
\end{tabularx}
\end{table}

\paragraph{The leading model depends on the request.}
Gemini leads on removal alone at 57.4\% Pass@1, while Astra leads on compound tasks at 52.0\% (Table~\ref{tab:request-results}).
The gap between request types ranges from 2.2 percentage points for Astra to 30.1 points for Kimi.
All 13 models score lower on compound tasks at both Pass@1 and Pass@4.
DeepSeek V4.1 Flash (1017) solves the most removal-only tasks in four attempts (51), while Gemini solves the most compound tasks (48).

\paragraph{How do the two rounds contribute to task success?}
Under Claude Code, mean Pass@1 is 43.2\% for removal alone and 29.7\% for joint removal and addition.
The two groups already differ in the first round, which agents pass in 55.0\% and 40.8\% of attempts, respectively.
Among initial successes, the observed revision failure rate is higher on compound tasks for 12 of the 13 models.
The pooled rates are 21.4\% for removal alone and 27.3\% for compound revisions (Table~\ref{tab:request-results}).
Figure~\ref{fig:request-intervals} shows the differences between the two groups and their bootstrap intervals.

\paragraph{Comparison at a common task mix.}
We reweight each group to match the distribution of upstream benchmarks across all 145 two-round tasks.
Mean Pass@1 remains higher for removal alone (39.8\%) than for joint removal and addition (33.1\%).

\reportplot{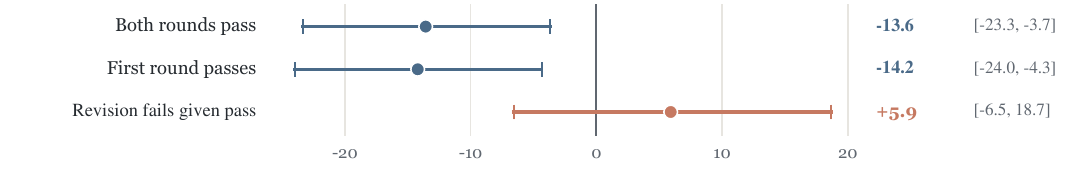}{Compound minus removal-only rates under Claude Code, in percentage points.
Dots show the observed differences and bars show 95\% bootstrap percentile intervals.
We resample tasks within each group 50,000 times, keeping all models and attempts for each task together.}

\clearpage
\subsubsection{Sensitivity to Attempt Selection}
\label{sec:sensitivity}

Gemini and Astra differ by only two successes across 640 attempts each.
How often would their ordering change if the evaluation retained just one attempt per task?
Motivated by the run-to-run variation studied in DeepSWE~\citep{huang2026deepswe}, we hold the 160 tasks fixed and draw one of the four recorded outcomes uniformly and independently for each task and model.

\paragraph{Exact score distribution.}
A task with $j$ successes contributes one solved task with probability $j/4$.
Let $h_j$ count tasks with $j$ successes for a given model.
The coefficient of $z^s$ in the following polynomial gives the probability of solving exactly $s$ tasks under this selection rule.
\begin{equation}
G(z)=\prod_{j=0}^{4}\left(1-\frac{j}{4}+\frac{j}{4}z\right)^{h_j}.
\label{eq:one-draw}
\end{equation}
The mean score equals Pass@1.
The distribution quantifies how the score varies with the choice of one recorded attempt per task.

\reportplot{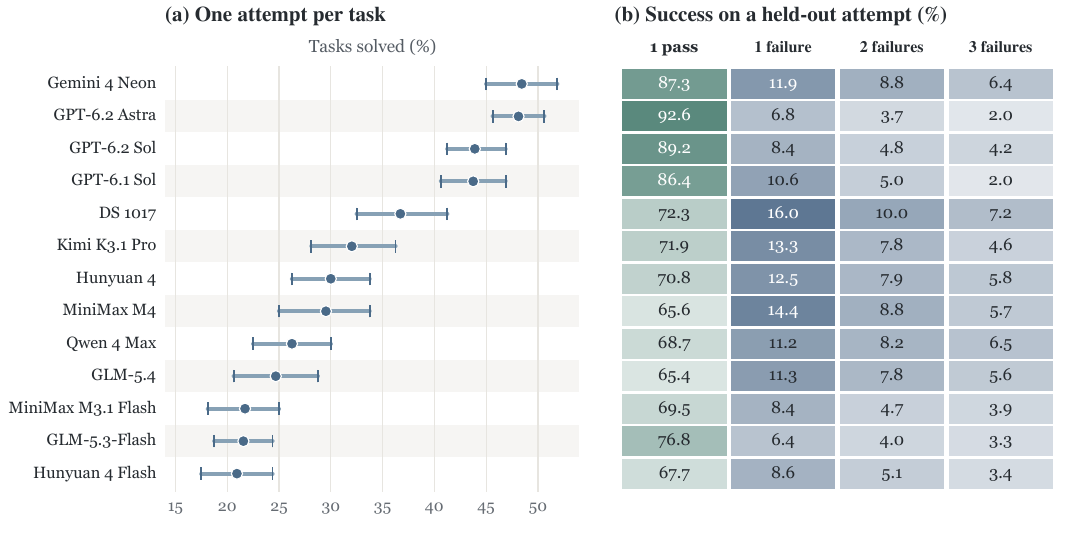}{Attempt selection under Claude Code.
Panel (a) shows the mean and the 2.5th and 97.5th percentiles of the fraction solved.
Panel (b) conditions on the outcomes of other attempts on the same task.
Darker shading indicates higher success rates within the green and blue groups separately.}

\paragraph{How often does the ranking change?}
The central intervals span 72 to 83 solved tasks for Gemini and 73 to 81 for Astra (Figure~\ref{fig:run-sensitivity}a).
Under independent draws, Gemini solves more tasks in 49.8\% of selections and Astra in 38.6\%.
They tie in the remaining 11.6\%.
GPT-6.2 Sol likewise leads GPT-6.1 Sol in 47.1\% of selections and trails in 41.8\%.

\paragraph{Does a success predict another success?}
We hold out one attempt and condition on a random sample of the remaining attempts without replacement, averaging over all such assignments across tasks.
Given one success, the held-out attempt succeeds 92.6\% of the time for Astra and 87.3\% for Gemini (Figure~\ref{fig:run-sensitivity}b).
Given one failure, the ordering reverses (6.8\% versus 11.9\%).
DeepSeek V4.1 Flash (1017) has the highest success rate given one, two, or three failures (16.0\%, 10.0\%, and 7.2\%).
For example, observing three failures leaves two possibilities.
A task that DeepSeek solves once contributes one way to hold out the success, whereas a task it never solves contributes four ways to hold out a failure.
The 22 tasks solved once and 71 never solved therefore give a conditional success rate of $22/(22+4\times71)=7.2\%$.
This calculation describes variation across recorded attempts without assuming that agents learn from earlier failures.

\Needspace{16\baselineskip}
\subsection{Cross Harness Analysis}
\label{sec:harness}

\subsubsection{Pass@1 Across Models and Harnesses}

We compare all 13 models under Claude Code and Codex 0.172.0 (Table~\ref{tab:harness}).
Gemini 4 Neon and DeepSeek V4.1 Flash (1017) also run under Antigravity CLI 1.5.9 (AGY).
We score each configuration on all 160 tasks.

\begin{table}[!htbp]
\centering
\caption{Pass@1 (\%) across harnesses on the 160-task benchmark.
Bold marks the highest score for each model.
$\Delta$ is the difference from Claude Code in percentage points, computed before rounding.}
\label{tab:harness}
\small
\definecolor{hCC}{HTML}{C67961}
\definecolor{hCodex}{HTML}{4A6A88}
\definecolor{hAGY}{HTML}{5B897B}
\definecolor{hGrid}{HTML}{E2DFD9}
\definecolor{hAxis}{HTML}{666C73}
\setlength{\tabcolsep}{3pt}
\renewcommand{\arraystretch}{1.07}
\setlength{\aboverulesep}{2.65pt}
\setlength{\belowrulesep}{2.65pt}
\setlength{\unitlength}{0.00738\linewidth}
\newcommand{\haxis}{%
  \begin{picture}(63,2)(-1,0)
    \color{hAxis}\rmfamily\footnotesize
    \put(0,1){\makebox(0,0){0}}%
    \put(15,1){\makebox(0,0){15}}%
    \put(30,1){\makebox(0,0){30}}%
    \put(45,1){\makebox(0,0){45}}%
    \put(60,1){\makebox(0,0){60\%}}%
  \end{picture}}
\newcommand{\hscore}[4]{%
  #1 & #4{#2} & #3 &
  \begin{picture}(63,2)(-1,0)
    \color{hGrid}\linethickness{0.38pt}%
    \multiput(0,-0.6)(15,0){5}{\line(0,1){3.2}}%
    \color{h#1}\linethickness{7.5pt}%
    \put(0,1){\line(1,0){#2}}%
  \end{picture}}
\newcommand{\hmodel}[3]{%
  \raisebox{-#1pt}[0pt][0pt]{\modelname{#2}{#3}}}
\begin{tabular*}{\linewidth}{@{\extracolsep{\fill}}llrr@{\hspace{14pt}}c@{}}
\toprule
\rowcolor{tablehead}
\textbf{Model} & \textbf{Harness} & \textbf{Pass@1} & \textbf{$\Delta$ (pp)} & \haxis \\
\midrule
\hmodel{10.7}{gemini-color}{Gemini 4 Neon} & \hscore{CC}{48.4}{---}{} \\
 & \hscore{Codex}{54.4}{\pos{\(+5.9\)}}{\textbf} \\
 & \hscore{AGY}{49.4}{\pos{\(+0.9\)}}{} \\
\arrayrulecolor{hGrid}\cmidrule[0.35pt]{1-4}\arrayrulecolor{black}
\hmodel{5.35}{openai}{GPT-6.2 Astra} & \hscore{CC}{48.1}{---}{} \\
 & \hscore{Codex}{53.8}{\pos{\(+5.6\)}}{\textbf} \\
\arrayrulecolor{hGrid}\cmidrule[0.35pt]{1-4}\arrayrulecolor{black}
\hmodel{5.35}{openai}{GPT-6.2 Sol} & \hscore{CC}{43.9}{---}{} \\
 & \hscore{Codex}{46.3}{\pos{\(+2.3\)}}{\textbf} \\
\arrayrulecolor{hGrid}\cmidrule[0.35pt]{1-4}\arrayrulecolor{black}
\hmodel{5.35}{openai}{GPT-6.1 Sol} & \hscore{CC}{43.8}{---}{} \\
 & \hscore{Codex}{48.1}{\pos{\(+4.4\)}}{\textbf} \\
\arrayrulecolor{hGrid}\cmidrule[0.35pt]{1-4}\arrayrulecolor{black}
\raisebox{-17.0pt}[0pt][0pt]{\shortstack[l]{\modelname{deepseek-color}{DeepSeek V4.1}\\[1.2pt]\hspace{1.4em}Flash (1017)}} & \hscore{CC}{36.7}{---}{} \\
 & \hscore{Codex}{37.2}{\pos{\(+0.5\)}}{\textbf} \\
 & \hscore{AGY}{30.2}{\negd{\(-6.6\)}}{} \\
\arrayrulecolor{hGrid}\cmidrule[0.35pt]{1-4}\arrayrulecolor{black}
\hmodel{5.35}{kimi-color}{Kimi K3.1 Pro} & \hscore{CC}{32.0}{---}{\textbf} \\
 & \hscore{Codex}{20.0}{\negd{\(-12.0\)}}{} \\
\arrayrulecolor{hGrid}\cmidrule[0.35pt]{1-4}\arrayrulecolor{black}
\hmodel{5.35}{hunyuan-color}{Hunyuan 4} & \hscore{CC}{30.0}{---}{\textbf} \\
 & \hscore{Codex}{28.8}{\negd{\(-1.3\)}}{} \\
\arrayrulecolor{hGrid}\cmidrule[0.35pt]{1-4}\arrayrulecolor{black}
\hmodel{5.35}{minimax-color}{MiniMax M4} & \hscore{CC}{29.5}{---}{} \\
 & \hscore{Codex}{30.6}{\pos{\(+1.1\)}}{\textbf} \\
\arrayrulecolor{hGrid}\cmidrule[0.35pt]{1-4}\arrayrulecolor{black}
\hmodel{5.35}{qwen-color}{Qwen 4 Max} & \hscore{CC}{26.3}{---}{} \\
 & \hscore{Codex}{30.6}{\pos{\(+4.4\)}}{\textbf} \\
\arrayrulecolor{hGrid}\cmidrule[0.35pt]{1-4}\arrayrulecolor{black}
\hmodel{5.35}{zhipu-color}{GLM-5.4} & \hscore{CC}{24.7}{---}{} \\
 & \hscore{Codex}{25.6}{\pos{\(+0.9\)}}{\textbf} \\
\arrayrulecolor{hGrid}\cmidrule[0.35pt]{1-4}\arrayrulecolor{black}
\hmodel{5.35}{minimax-color}{MiniMax M3.1 Flash} & \hscore{CC}{21.7}{---}{} \\
 & \hscore{Codex}{23.1}{\pos{\(+1.4\)}}{\textbf} \\
\arrayrulecolor{hGrid}\cmidrule[0.35pt]{1-4}\arrayrulecolor{black}
\hmodel{5.35}{zhipu-color}{GLM-5.3-Flash} & \hscore{CC}{21.6}{---}{\textbf} \\
 & \hscore{Codex}{10.0}{\negd{\(-11.6\)}}{} \\
\arrayrulecolor{hGrid}\cmidrule[0.35pt]{1-4}\arrayrulecolor{black}
\hmodel{5.35}{hunyuan-color}{Hunyuan 4 Flash} & \hscore{CC}{20.9}{---}{} \\
 & \hscore{Codex}{22.5}{\pos{\(+1.6\)}}{\textbf} \\
\bottomrule
\end{tabular*}
\end{table}

On the two-round subset, mean Pass@1 under Codex is 44.9\% for removal alone and 28.6\% for compound requests, weighting each model equally.
All 31 model and harness configurations score lower on compound tasks.

On the full benchmark, Codex scores higher for 10 of 13 models.
Gemini and Astra gain 5.9 and 5.6 percentage points, respectively.
The two largest declines occur for Kimi K3.1 Pro (12.0 points) and GLM-5.3-Flash (11.6 points).
Kimi uses a protocol adapter under Codex, so its result also reflects that configuration.

The ordering of Kimi and MiniMax M4 reverses.
Kimi leads by 2.5 points under CC and trails by 10.6 points under Codex.
Gemini scores 49.4\% under AGY, between CC (48.4\%) and Codex (54.4\%).

\paragraph{A lower initial pass rate can still yield more completed tasks.}
On the two-round tasks, Qwen 4 Max passes the initial request less often under Codex than under CC (39.3\% versus 41.9\%).
Among those initial successes, however, only 14.0\% fail the revision under Codex, compared with 30.9\% under CC.
This difference more than offsets the initial gap, giving Codex a 4.4 percentage point advantage on the full benchmark.

\Needspace{15\baselineskip}
\subsubsection{DeepSeek V4.1 Flash (1017) Across Six Harnesses}

We hold the model fixed and vary the harness.
The leading harness changes as the attempt budget increases (Table~\ref{tab:ds-harness}).

\begin{table}[!htbp]
\centering
\caption{\modelname{deepseek-color}{DeepSeek V4.1 Flash (1017)} scores across six harnesses on the 160-task benchmark.
All pass rates are percentages.
Pass@4 counts tasks solved at least once, and Pass$^{4}$ counts tasks solved on all four attempts.
The last two columns count successful attempts and distinct tasks solved at least once.}
\label{tab:ds-harness}
\small
\setlength{\tabcolsep}{2.4pt}
\renewcommand{\arraystretch}{1.13}
\begin{tabularx}{\linewidth}{@{}l*{5}{>{\centering\arraybackslash}X}cc@{}}
\toprule
\rowcolor{tablehead}
\textbf{Harness} & \textbf{Pass@1} & \textbf{Pass@2} & \textbf{Pass@3} & \textbf{Pass@4} & \textbf{Pass$^{4}$} & \textbf{Successes} & \textbf{Tasks solved} \\
\midrule
Claude Code 2.1.110 & 36.7 & \best{46.9} & \best{52.2} & \best{55.6} & 18.8 & 235 & \best{89} \\
\rowcolor{rowalt}
Codex 0.172.0 & 37.2 & 45.6 & 49.5 & 51.9 & 21.3 & 238 & 83 \\
DeepSeek-Harness 0.2.2-rc.5 & \best{37.3} & 46.3 & 50.9 & 53.8 & \best{21.9} & \best{239} & 86 \\
\rowcolor{rowalt}
OpenCode 1.19.6 & 35.9 & 44.7 & 48.4 & 50.6 & 18.8 & 230 & 81 \\
Pi 1.7.0 & 35.5 & 46.4 & 50.9 & 53.1 & 14.4 & 227 & 85 \\
\rowcolor{rowalt}
Antigravity CLI 1.5.9 & 30.2 & 40.2 & 45.6 & 48.8 & 13.1 & 193 & 78 \\
\bottomrule
\end{tabularx}
\end{table}

DeepSeek-Harness leads at Pass@1 (37.3\%) and Pass$^{4}$ (21.9\%).
It solves 35 tasks on all four attempts, five more than CC.
CC leads at Pass@2, Pass@3, and Pass@4, reaching 89 distinct tasks.
Of these, 22 are solved exactly once, compared with 18 under DeepSeek-Harness and 15 under Codex.

\paragraph{Where do attempts fail?}
We examine the initial request and the revision separately on the 145 two-round tasks (Table~\ref{tab:ds-transitions}).
Among attempts with both verdicts, DeepSeek-Harness has the most first-round successes (313), but it also loses the most of these successes on revision (74).
Pi has the lowest conditional revision failure rate (21.7\%).
It passes the initial request in 290 paired attempts, leaving fewer opportunities to pass both rounds.

\begin{table}[!htbp]
\centering
\caption{\modelname{deepseek-color}{DeepSeek V4.1 Flash (1017)} on the two-round tasks.
P and F denote pass and fail in round order.
The four transition columns count paired round outcomes.
The last two columns give conditional revision failure and recovery rates (\%) among attempts with both verdicts.}
\label{tab:ds-transitions}
\small
\setlength{\tabcolsep}{4pt}
\renewcommand{\arraystretch}{1.13}
\begin{tabularx}{\linewidth}{@{}l*{4}{>{\centering\arraybackslash}X}cc@{}}
\toprule
\rowcolor{tablehead}
\textbf{Harness} & \textbf{P2P} & \textbf{P2F} & \textbf{F2P} & \textbf{F2F} & $F_2\mid P_1$ & $P_2\mid F_1$ \\
\midrule
Claude Code & 235 & 70 & 51 & 202 & 23.0 & \best{20.2} \\
\rowcolor{rowalt}
Codex & 238 & 69 & 49 & 200 & 22.5 & 19.7 \\
DeepSeek-Harness & \best{239} & 74 & 41 & 204 & 23.6 & 16.7 \\
\rowcolor{rowalt}
OpenCode & 230 & 65 & 47 & 220 & 22.0 & 17.6 \\
Pi & 227 & 63 & 43 & 219 & \best{21.7} & 16.4 \\
\rowcolor{rowalt}
Antigravity CLI & 193 & 59 & 35 & 222 & 23.4 & 13.6 \\
\bottomrule
\end{tabularx}
\end{table}

CC and Codex differ by only three joint successes (235 and 238).
Under Codex, 69 initial successes become failures, and 49 initial failures become passes.
A second-round pass after an initial failure does not earn task credit because the agent has already missed a required round.

\subsubsection{Harness Comparisons on Matched Tasks}
\label{sec:matched}

Does the choice of tasks change which harness performs better?
For each model, we match two-round tasks across its harnesses by requiring a recorded verdict for every attempt under each harness.
The resulting sets contain 95 to 145 tasks.
Each comparison holds the tasks fixed within a model, although the sets can differ across models.

The direction of the Pass@1 gap between Codex and CC is unchanged for all 13 models (Figure~\ref{fig:harness-gaps}).
Kimi's deficit narrows from 12.0 to 11.3 points on its 119 matched tasks.
For GLM-5.3-Flash, the matched set includes all 145 two-round tasks.
Its deficit widens to 12.8 points because restricting the comparison to those tasks removes the multi-round tasks that neither harness solves.

\reportplot{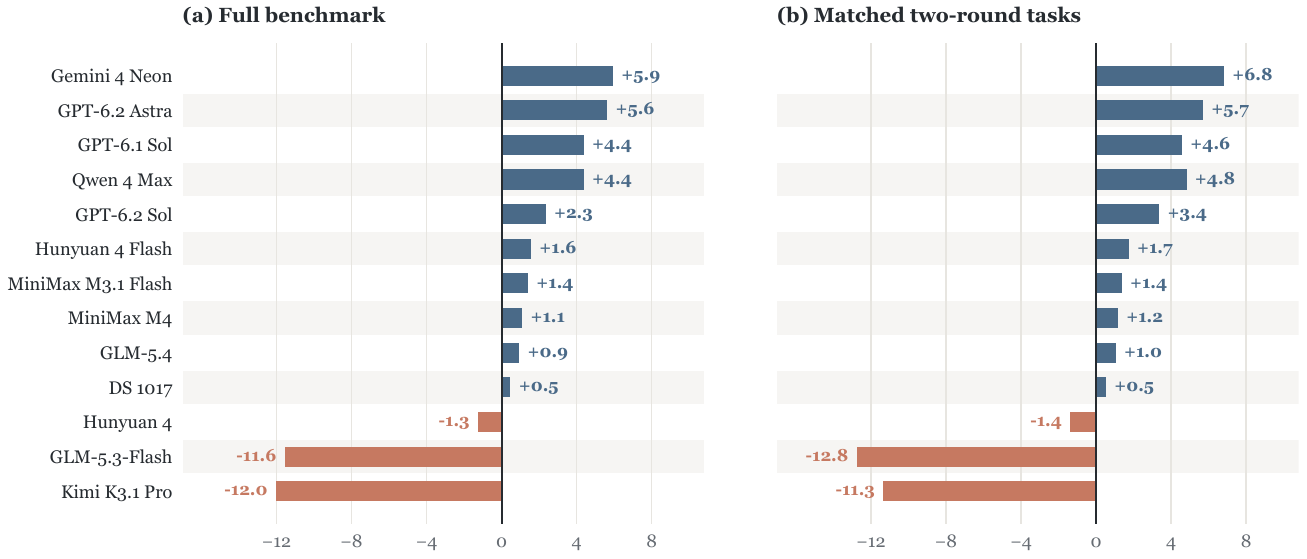}{Codex minus Claude Code Pass@1 in percentage points.
Panel (a) uses the full benchmark.
Panel (b) uses the matched two-round tasks for each model.
Blue bars favor Codex and orange bars favor Claude Code.}

\reportplot{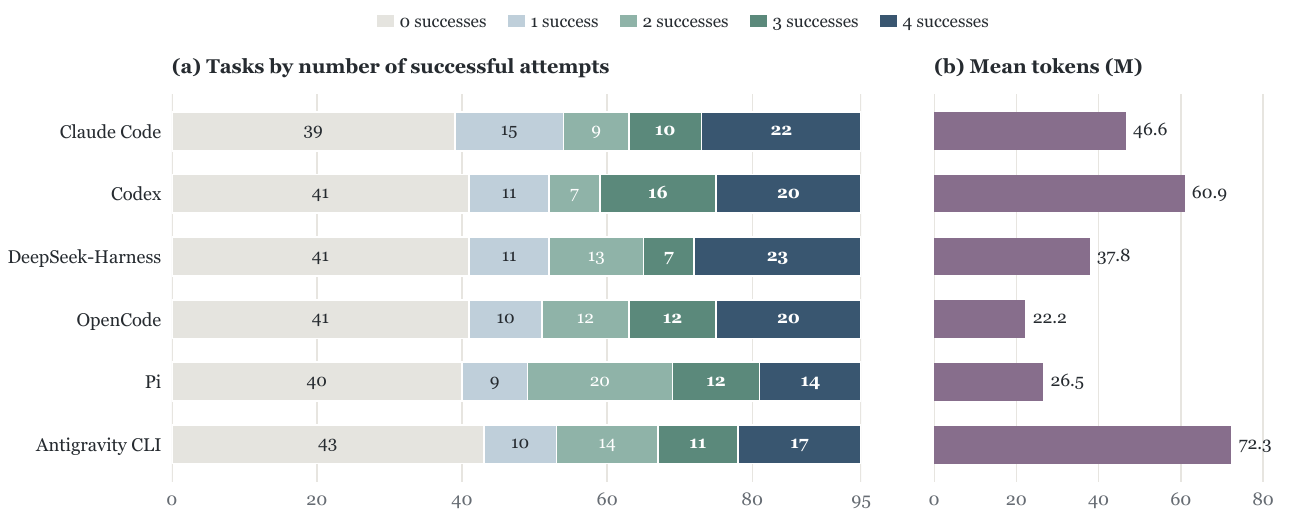}{DeepSeek V4.1 Flash (1017) on the 95 two-round tasks matched across all six harnesses.
Panel (a) counts tasks by the number of successes in four attempts.
Panel (b) reports mean total tokens per attempt, including cache reads.}

\paragraph{Token use at the same Pass@4.}
On these 95 tasks, Codex, DeepSeek-Harness, and OpenCode each solve 54 tasks at least once (Figure~\ref{fig:harness-distribution}).
Their mean token use ranges from 22.2 million under OpenCode to 60.9 million under Codex.
CC solves the most tasks (56), while DeepSeek-Harness solves the most on all four attempts (23).
The leaders for Pass@4 and Pass$^{4}$ therefore agree with the full benchmark.
In each case, the leading harness solves just one more task than the runner-up.

\subsubsection{Do Different Harnesses Solve the Same Tasks?}
\label{sec:harness-overlap}

The 95 matched tasks let us compare which tasks each harness solves with DeepSeek V4.1 Flash (1017).
We count a task as solved by a harness if at least one of its four attempts passes both rounds.
All six harnesses solve 36 of these tasks, and none solves 25.
For the other 34 tasks, at least one harness succeeds and at least one fails on all four attempts.

\reportplot{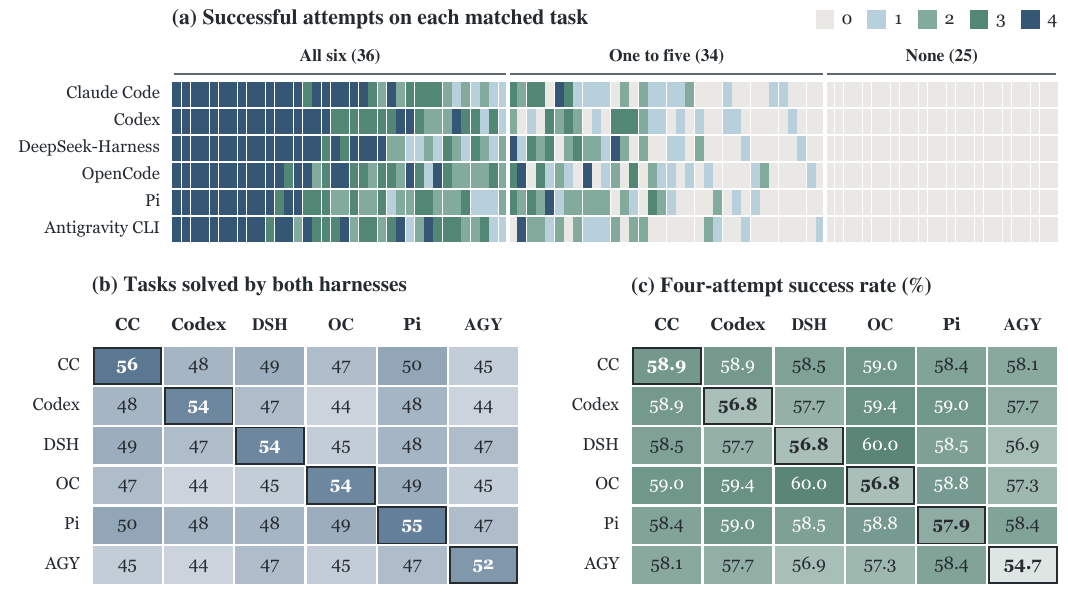}{DeepSeek V4.1 Flash (1017) across six harnesses.
Each column in (a) represents one matched task, grouped by how many harnesses solve it.
Panel (b) counts tasks solved by both harnesses.
Panel (c) shows the probability of at least one success with two attempts per harness.
Diagonal cells use four attempts from one harness.
DSH and OC denote DeepSeek-Harness and OpenCode.}

\paragraph{Equal scores can hide different successes.}
DeepSeek-Harness and OpenCode each solve 54 tasks, but only 45 of these tasks overlap (Figure~\ref{fig:harness-overlap}b).
Each solves nine tasks that the other misses.
Across all pairs, CC and Pi share the most solved tasks (50), while Codex shares only 44 with each of OpenCode and AGY.

\paragraph{Does splitting four attempts help?}
For each task and each pair of harnesses, we select two of the four attempts from each harness without replacement.
We average the indicator of at least one success over all 36 selections and then over the 95 tasks.
The same pair is used for every task.
This comparison fixes the number of attempts while allowing token use to vary.

DeepSeek-Harness and OpenCode achieve 60.0\% together, compared with 56.8\% for either harness alone (Figure~\ref{fig:harness-overlap}c).
The gain over the strongest single harness (CC, 58.9\%) is 1.0 percentage point using unrounded rates.
We rank all 15 pairs on the same 95 tasks, with DeepSeek-Harness and OpenCode ranking first.

\subsubsection{Which Round Accounts for the Harness Gap?}
\label{sec:gap-components}

An advantage on the initial implementation can mask a disadvantage on the revision.
Let $u$ be the fraction of scheduled two-round attempts with a paired verdict and a first-round pass.
Let $v$ be the fraction of these attempts that also pass the revision.
Since all successes come from two-round tasks, full-benchmark Pass@1 in percent is $100(145/160)uv$.

Let $\Delta$ denote Codex minus CC and let bars denote means across the two harnesses.
The following identity separates the two contributions.
\begin{equation}
\Delta\,\text{Pass@1} = 100\frac{145}{160}
\Big(\underbrace{\bar v\,\Delta u}_{\text{initial implementation}}+
\underbrace{\bar u\,\Delta v}_{\text{conditional revision}}\Big).
\label{eq:harness-gap}
\end{equation}
This decomposition gives the same weight to both orders of changing $u$ and $v$.

\reportplot{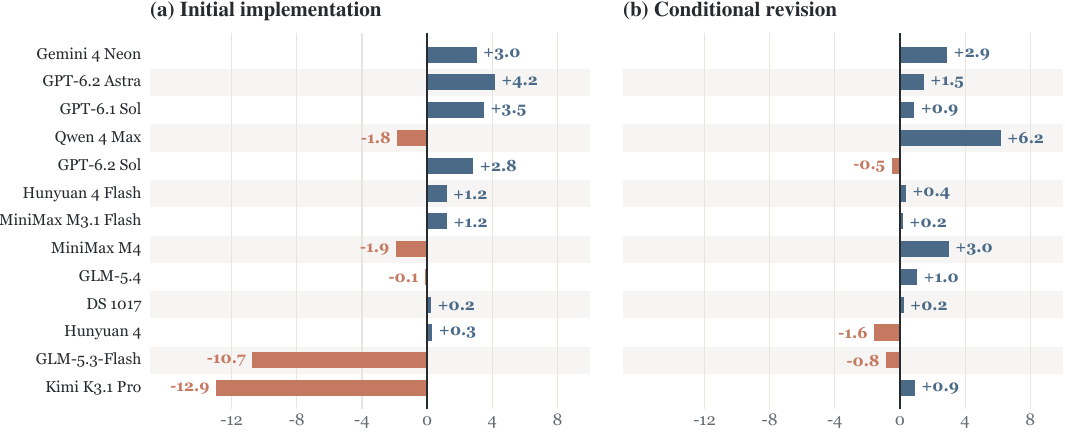}{Contributions to the Codex minus CC gap in Pass@1 (percentage points).
Each panel weights the change in one rate by the mean of the other.
The two contributions sum to the full gap in Figure~\ref{fig:harness-gaps}a before rounding.}

The two contributions have opposite signs for six of the 13 models (Figure~\ref{fig:harness-components}).
For Qwen 4 Max, MiniMax M4, and GLM-5.4, a higher conditional revision rate under Codex offsets a lower initial success rate.
For Kimi K3.1 Pro, the revision gain of 0.9 points offsets little of the 12.9-point initial deficit.
Each conditional revision rate describes the tasks on which that harness passed the first round.

\subsection{Efficiency Analysis}
\label{sec:efficiency}
\subsubsection{Interaction Efficiency on Matched Tasks}

SWE-Marathon examines token use within tasks and NL2Repo-Bench relates interaction counts to performance~\citep{desai2026marathon,ding2026nl2repo}.
We hold the model and the 95 tasks from Section~\ref{sec:matched} fixed.
For each harness, we divide total turns and total tokens across all attempts, including failures, by the number of successful attempts.
We count each solver request as one turn and include cache reads in token totals.

\begin{table}[!htbp]
\centering
\caption{Resource use per successful attempt for \modelname{deepseek-color}{DeepSeek V4.1 Flash (1017)} on matched tasks.
Tokens per turn are in thousands and tokens per success in millions.}
\label{tab:matched-efficiency}
\small
\setlength{\tabcolsep}{4pt}
\renewcommand{\arraystretch}{1.13}
\begin{tabularx}{\linewidth}{@{}Xrrrr@{}}
\toprule
\rowcolor{tablehead}
\textbf{Harness} & \textbf{Pass@1 (\%)} & \textbf{Turns/success} & \textbf{kTok/turn} & \textbf{MTok/success} \\
\midrule
Claude Code & 39.7 & 482.3 & 243.1 & 117.3 \\
\rowcolor{rowalt}
Codex & \best{40.3} & 1,112.1 & 136.0 & 151.2 \\
DeepSeek-Harness & 39.5 & 664.3 & 144.1 & 95.7 \\
\rowcolor{rowalt}
OpenCode & 39.5 & \best{336.6} & 167.0 & \best{56.2} \\
Pi & 37.1 & 374.2 & 191.0 & 71.5 \\
\rowcolor{rowalt}
Antigravity CLI & 36.6 & 1,152.4 & 171.4 & 197.5 \\
\bottomrule
\end{tabularx}
\end{table}

OpenCode and DeepSeek-Harness each record 150 successful attempts (Table~\ref{tab:matched-efficiency}).
OpenCode uses 16\% more tokens per turn but requires 49\% fewer turns per success.
Its total token volume per success is therefore 41\% lower.
Codex records three more successes than OpenCode but uses 2.69 times as many tokens per success.

\subsubsection{Token Use and Task Success}

We compare Pass@1 on all scheduled attempts with resource use on scored attempts for the same 13 models under CC.
Token totals include input, cache reads, cache writes, and output as reported by each endpoint.
Repeated reads of the same context contribute tokens on each turn.
We compute quantiles over individual attempts and compare mean token use and cost across models.

\reportplot{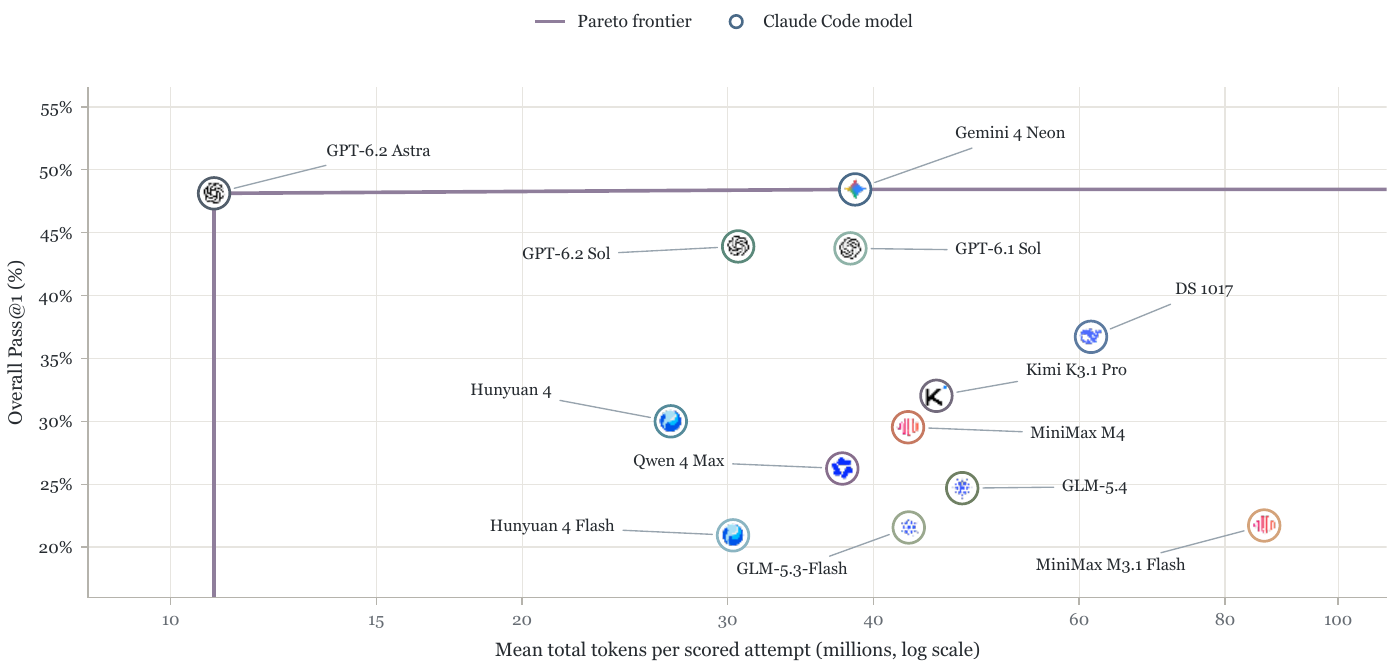}{Pass@1 versus mean total tokens per scored attempt.
Each marker represents one model under Claude Code.
The horizontal axis is logarithmic.}

Astra averages 10.9 million tokens per attempt at 48.1\% Pass@1 (Figure~\ref{fig:pareto-million}).
Gemini averages 38.6 million at 48.4\%.
Tokenization and the mix of scored tasks vary by model.

\reportplot{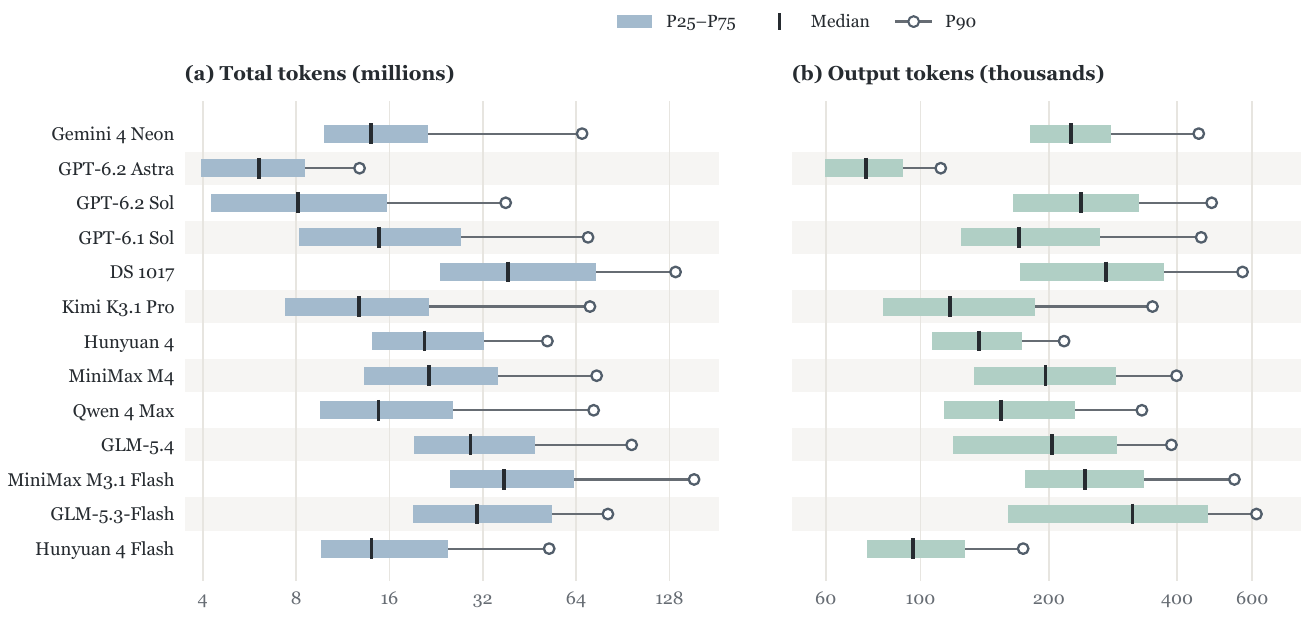}{Token distributions for scored CC attempts.
Bars span the middle half of attempts, vertical ticks mark medians, and circles show the 90th percentile.
Both horizontal axes are logarithmic.}

For Gemini under CC, the 90th percentile reaches 66.9 million total tokens, 4.8 times the median.
For output alone, it reaches 450,000 tokens, twice the median (Figure~\ref{fig:token-quantiles}).

\subsubsection{Resource Use by Outcome}

An unsuccessful attempt can consume substantial resources even when it receives no credit.
To separate this effect from task length, we first compare successful and unsuccessful attempts within the two-round subset (Figure~\ref{fig:resource-outcomes}).
All successes come from this subset, so we recover failure totals by subtracting successful runs from the two-round totals.

\reportplot{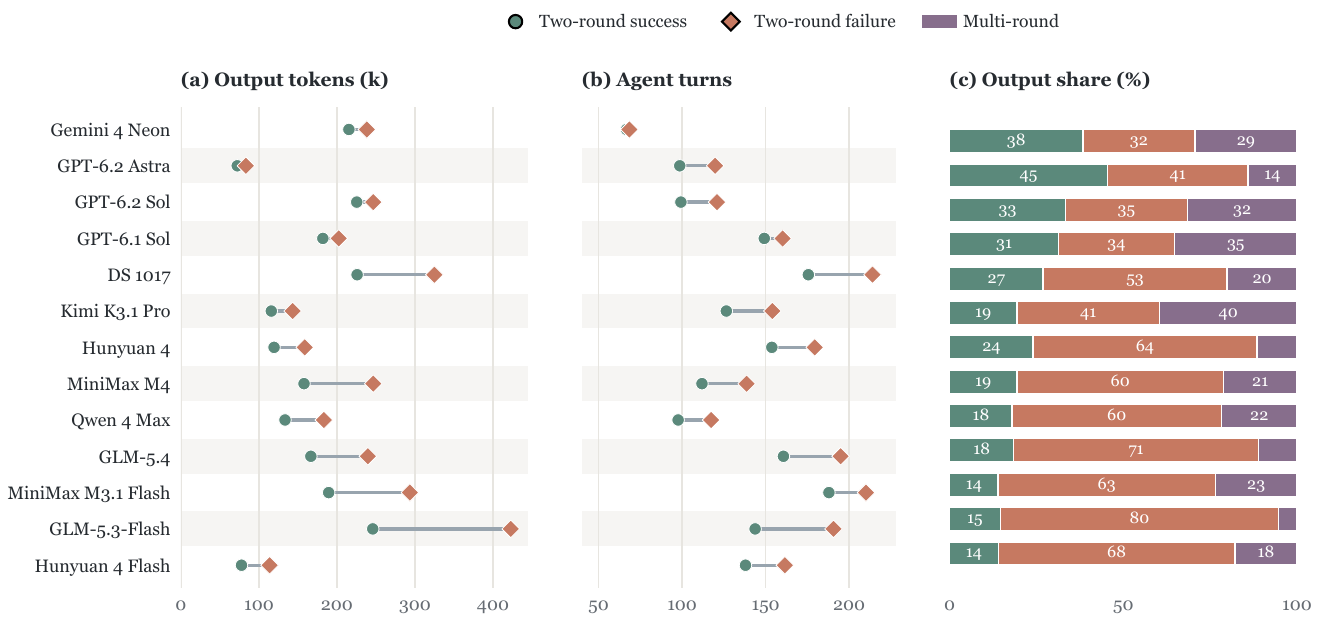}{Resource use by outcome under CC.
Panels (a) and (b) show means over scored two-round attempts.
Panel (c) partitions each model's recorded output tokens across the two outcomes and all multi-round attempts.
Unobserved resource counts are excluded.}

For every model, unsuccessful two-round attempts use more output tokens and take more turns on average.
The increase in mean output ranges from 9.4\% for GPT-6.2 Sol to 71.9\% for GLM-5.3-Flash.
For DeepSeek V4.1 Flash (1017), successful attempts average 226,000 output tokens and 176 turns, compared with 325,000 tokens and 214 turns for unsuccessful attempts.
These are descriptive comparisons across tasks of varying difficulty.

\begin{table}[!htbp]
\centering
\caption{Resource use and tool calls under Claude Code.
Output tokens are medians in thousands.
\emph{Calls} denotes the mean number of tool calls per recorded trajectory.
The final columns show each activity's share of all calls (\%).}
\label{tab:usage}
\small
\setlength{\tabcolsep}{2pt}
\renewcommand{\arraystretch}{1.10}
\begin{tabularx}{\linewidth}{@{}l*{6}{>{\centering\arraybackslash}X}@{}}
\toprule
\rowcolor{tablehead}
& \multicolumn{2}{c}{\textbf{Output tokens (k)}} & & \multicolumn{3}{c}{\textbf{Share of calls (\%)}} \\
\cmidrule(lr){2-3}\cmidrule(l){5-7}
\rowcolor{tablehead}
\textbf{Model} & \textbf{Two rounds} & \textbf{Multi-round} & \textbf{Calls} & \textbf{Inspect} & \textbf{Edit} & \textbf{Test} \\
\midrule
\modelname{gemini-color}{Gemini 4 Neon} & 216.2 & 822.8 & 244.7 & 45.8 & 32.7 & 7.4 \\
\rowcolor{rowalt}
\modelname{openai}{GPT-6.2 Astra} & 73.2 & 472.1 & 296.6 & 47.9 & 32.2 & 5.9 \\
\modelname{openai}{GPT-6.2 Sol} & 229.1 & 1375.6 & 574.6 & 60.1 & 23.8 & 3.1 \\
\rowcolor{rowalt}
\modelname{openai}{GPT-6.1 Sol} & 164.7 & 1124.8 & 535.0 & 54.5 & 28.4 & 4.4 \\
\modelname{deepseek-color}{DeepSeek V4.1 Flash (1017)} & 263.5 & 665.3 & 276.9 & 30.8 & 21.6 & 20.5 \\
\rowcolor{rowalt}
\modelname{kimi-color}{Kimi K3.1 Pro} & 109.6 & 724.4 & 562.5 & 59.7 & 19.0 & 4.4 \\
\modelname{hunyuan-color}{Hunyuan 4} & 132.0 & 182.8 & 211.9 & 47.5 & 26.6 & 11.8 \\
\rowcolor{rowalt}
\modelname{minimax-color}{MiniMax M4} & 183.7 & 480.5 & 210.0 & 29.6 & 30.3 & 16.2 \\
\modelname{qwen-color}{Qwen 4 Max} & 147.1 & 401.3 & 183.2 & 40.3 & 34.3 & 11.9 \\
\rowcolor{rowalt}
\modelname{zhipu-color}{GLM-5.4} & 195.8 & 230.8 & 234.0 & 41.5 & 26.4 & 21.3 \\
\modelname{minimax-color}{MiniMax M3.1 Flash} & 227.5 & 818.0 & 326.7 & 31.9 & 24.6 & 18.7 \\
\rowcolor{rowalt}
\modelname{zhipu-color}{GLM-5.3-Flash} & 344.1 & 199.1 & 205.1 & 37.8 & 30.7 & 16.4 \\
\modelname{hunyuan-color}{Hunyuan 4 Flash} & 92.0 & 174.2 & 228.4 & 45.8 & 29.4 & 10.3 \\
\bottomrule
\end{tabularx}
\end{table}

Multi-round tasks account for 39.5\% of Kimi's recorded output tokens and 5.2\% of those for GLM-5.3-Flash.
Median output increases on multi-round tasks for 12 models (Table~\ref{tab:usage}).
For GLM-5.3-Flash, it falls from 344,100 to 199,100 tokens even as the median number of turns rises from 153 to 265.5.

\Needspace{26\baselineskip}
\subsection{Inference Cost Analysis}
\label{sec:cost}

We price each scored attempt using recorded token and cache usage at December 21, 2026 rates.
We apply peak pricing to DeepSeek V4.1 Flash (1017) and exclude grading costs.

\reportplot{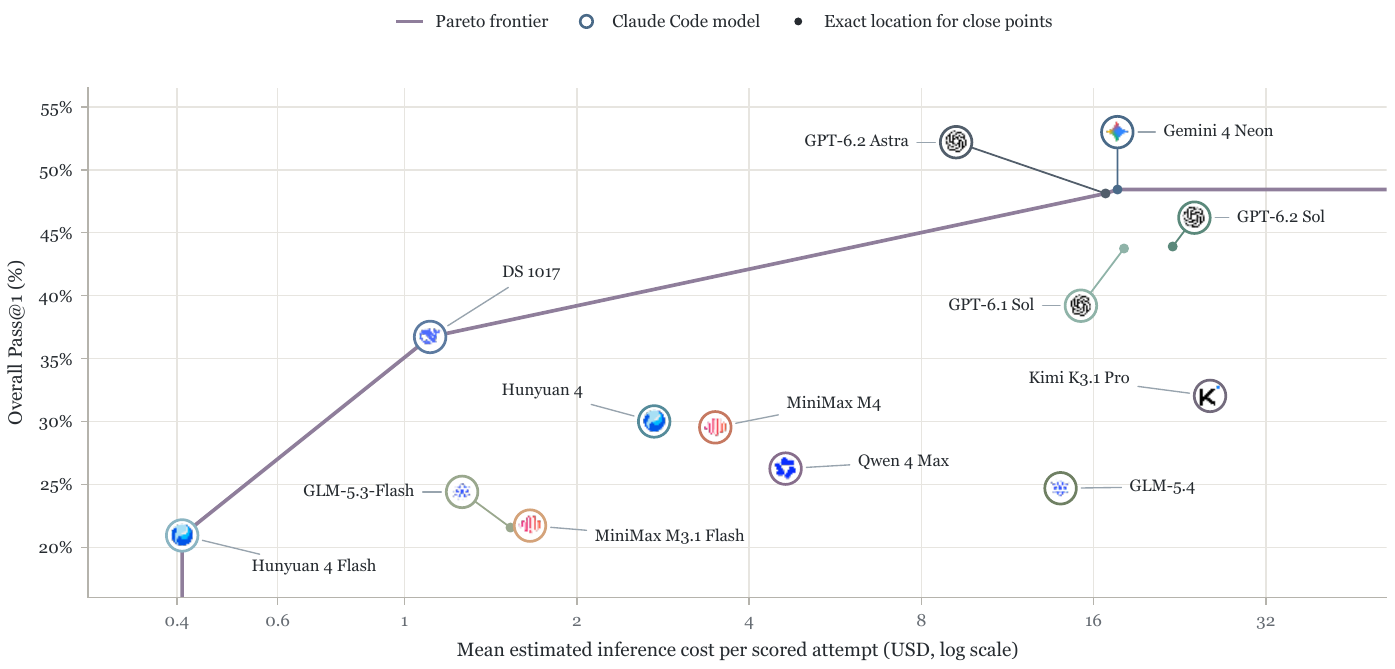}{Claude Code Pass@1 versus mean estimated cost per scored attempt in USD on a logarithmic scale.
Small dots locate closely spaced configurations.
Table~\ref{tab:two-round-resources} restricts the comparison to two-round tasks.}

The cost frontier includes Hunyuan 4 Flash (\$0.41), DeepSeek V4.1 Flash (1017) (\$1.11), Astra (\$16.78), and Gemini (\$17.61) (Figure~\ref{fig:pareto-usd}).
DeepSeek V4.1 Flash (1017) uses 5.6 times as many tokens per attempt as Astra at about one fifteenth of the cost, reflecting differences in token prices and cache usage.

\begin{table}[!htbp]
\centering
\caption{Claude Code results on the 145 two-round tasks.
Pass@1 includes all scheduled attempts.
Tokens and estimated inference costs are means per scored attempt.
Bold marks the models on each frontier.}
\label{tab:two-round-resources}
\small
\setlength{\tabcolsep}{4pt}
\renewcommand{\arraystretch}{1.12}
\begin{tabularx}{\linewidth}{@{}l*{3}{>{\centering\arraybackslash}X}@{}}
\toprule
\rowcolor{tablehead}
\textbf{Model} & \textbf{Pass@1 (\%)} & \textbf{Tokens (M)} & \textbf{Cost (USD)} \\
\midrule
\modelname{gemini-color}{Gemini 4 Neon} & \best{53.4} & \best{16.21} & \best{10.42} \\
\rowcolor{rowalt}
\modelname{openai}{GPT-6.2 Astra} & 53.1 & \best{6.86} & 11.29 \\
\modelname{openai}{GPT-6.2 Sol} & 48.4 & 10.87 & \best{6.50} \\
\rowcolor{rowalt}
\modelname{openai}{GPT-6.1 Sol} & 48.3 & 19.05 & 10.25 \\
\modelname{deepseek-color}{DeepSeek V4.1 Flash (1017)} & 40.5 & 49.03 & \best{0.83} \\
\rowcolor{rowalt}
\modelname{kimi-color}{Kimi K3.1 Pro} & 35.3 & 15.69 & 12.51 \\
\modelname{hunyuan-color}{Hunyuan 4} & 33.1 & 24.29 & 2.44 \\
\rowcolor{rowalt}
\modelname{minimax-color}{MiniMax M4} & 32.6 & 25.52 & 2.13 \\
\modelname{qwen-color}{Qwen 4 Max} & 29.0 & 17.86 & 2.54 \\
\rowcolor{rowalt}
\modelname{zhipu-color}{GLM-5.4} & 27.2 & 32.95 & 9.92 \\
\modelname{minimax-color}{MiniMax M3.1 Flash} & 24.0 & 45.13 & 0.93 \\
\rowcolor{rowalt}
\modelname{zhipu-color}{GLM-5.3-Flash} & 23.8 & 40.85 & 1.47 \\
\modelname{hunyuan-color}{Hunyuan 4 Flash} & 23.1 & 17.16 & \best{0.24} \\
\bottomrule
\end{tabularx}
\end{table}

\paragraph{Sensitivity to task length.}
Because the mix of scored tasks varies by model, the frontiers describe observed resource use and do not predict the cost of rerunning identical workloads.
We recompute both frontiers on the 145 two-round tasks (Table~\ref{tab:two-round-resources}).
Astra and Gemini remain on the token frontier.
GPT-6.2 Sol joins the cost frontier at \$6.50 per scored attempt and 48.4\% Pass@1.
Astra leaves the cost frontier because Gemini achieves a higher two-round Pass@1 (53.4\% versus 53.1\%) at a lower mean cost (\$10.42 versus \$11.29).

\clearpage
\reportplot{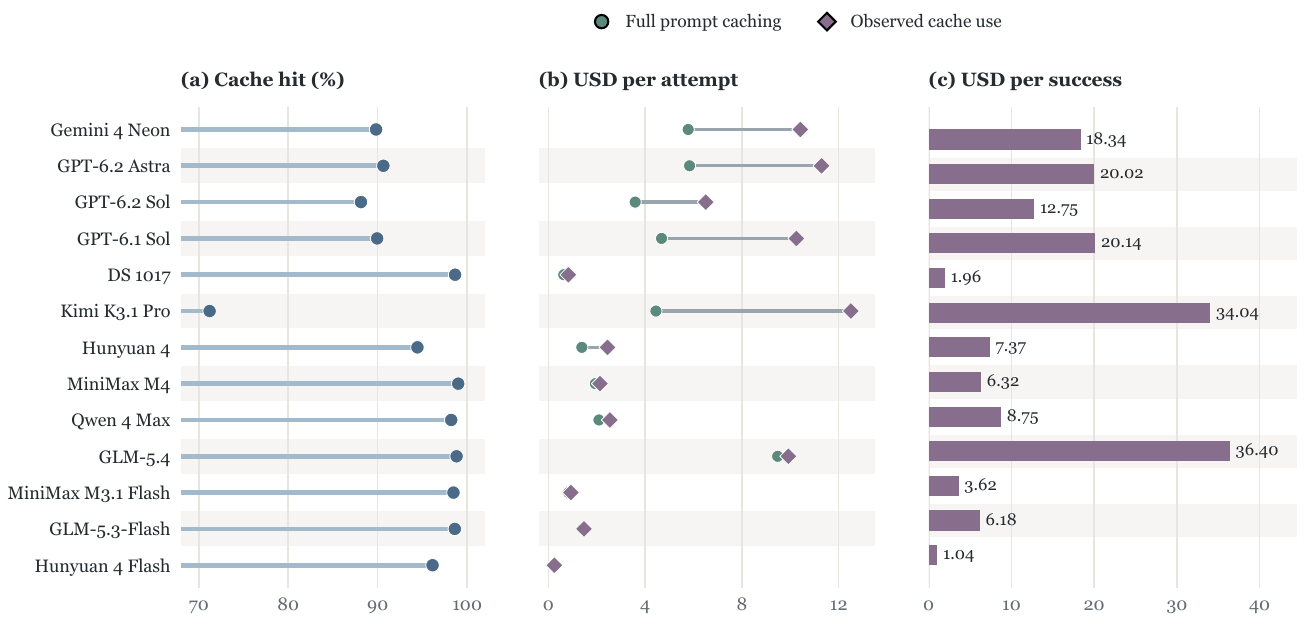}{Two-round inference costs under CC.
Panel (a) shows the share of prompt tokens read from cache.
Panel (b) compares observed caching with a hypothetical fully cached prompt at the same output length.
Panel (c) allocates the estimated cost of all scored attempts to successful attempts.}

\paragraph{Sensitivity to prompt caching.}
Pricing all prompt tokens as cache reads reduces estimated two-round costs by 64.5\% for Kimi and 4.4\% for GLM-5.4 (Figure~\ref{fig:cache-pricing}).
Their observed cache shares are 71.2\% and 98.8\%, respectively.
Including failed attempts, the estimated cost per success is \$1.96 for DeepSeek V4.1 Flash (1017) and \$20.02 for Astra.

\subsection{Model Behavior}
\label{sec:behavior}
\subsubsection{Tool Selection}

The 7,995 scored CC attempts contain 2,494,127 recorded tool calls.
We count solver requests as turns, including those without a visible action.
We classify shell commands by operation and weight each recorded call equally within a model.

\reportplot{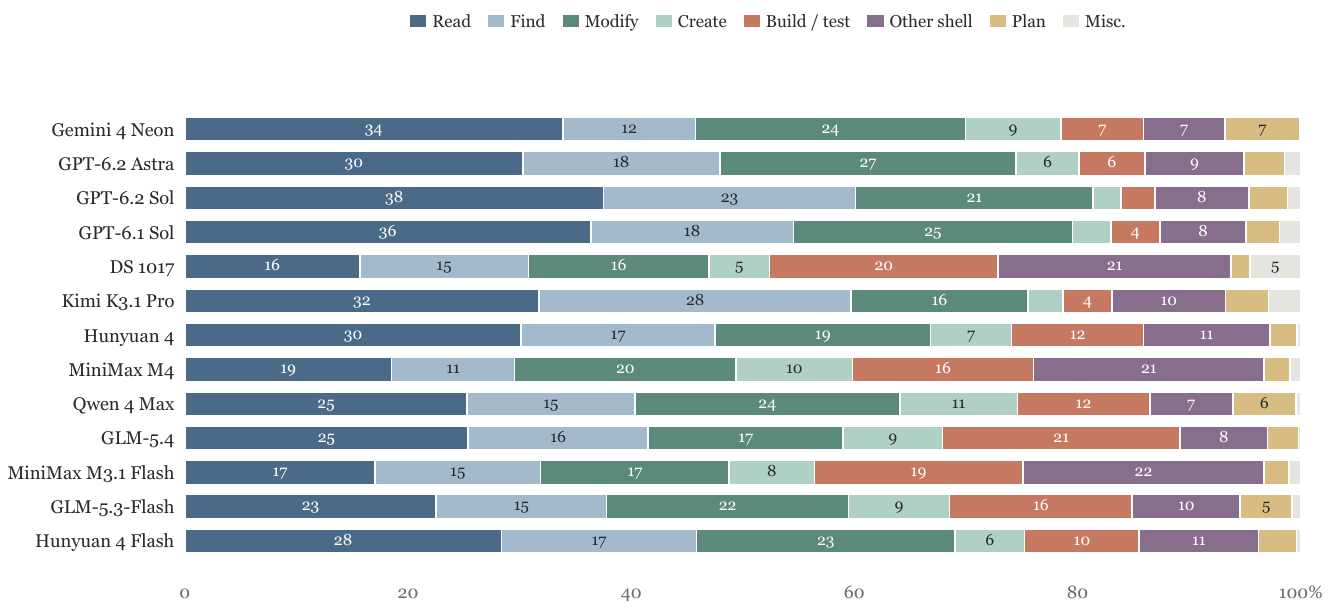}{Tool use under Claude Code.
Read includes shell file reads, Find includes shell searches, and Build / test includes shell builds and tests.
Other shell covers the remaining shell operations.}

GPT-6.2 Sol devotes 60.1\% of its calls to reading and searching and 3.1\% to builds and tests (Figure~\ref{fig:tool-composition}).
For DeepSeek V4.1 Flash (1017), the shares are 30.8\% and 20.5\%.
The share of edits to existing files ranges from 65.5\% for MiniMax M4 to 89.6\% for GPT-6.2 Sol.

\clearpage
\reportplot{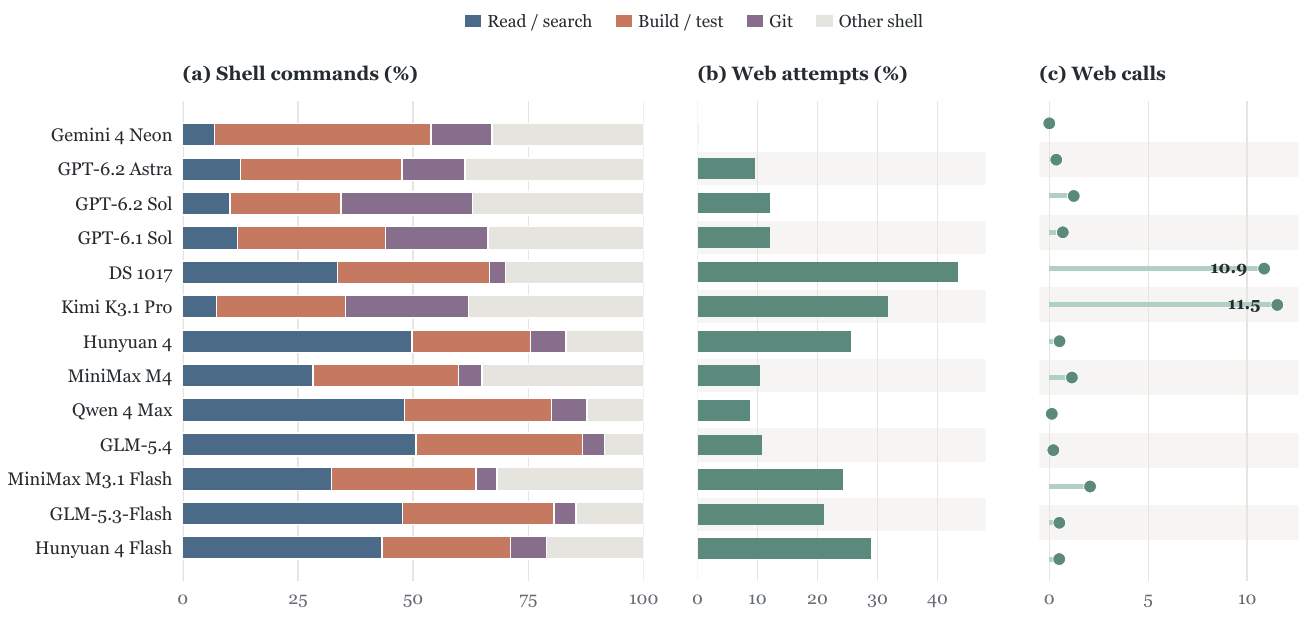}{Shell commands and attempted web access in offline environments.
Panel (a) uses shell calls alone.
Panels (b) and (c) show the share of trajectories with a web call and the mean number of web calls across all recorded trajectories.}

\paragraph{Shell use and offline requests.}
Builds and tests account for 46.9\% of Gemini's shell calls, although they represent only 7.4\% of its total calls.
Across all models, Kimi and DeepSeek V4.1 Flash (1017) account for 75.4\% of the 18,124 attempted web calls (Figure~\ref{fig:shell-web}).
Their means are similar at 11.5 and 10.9 calls per trajectory, yet the calls occur in 31.8\% and 43.4\% of trajectories, respectively.

\subsubsection{How Tool Use Changes Across Turns}

We group tool calls by their position in the trajectory.
A turn here refers to an agent interaction within a task.
Several turns can occur before the next user request.
We weight each model's share of each activity by its recorded call count in that window.
Rounding the model-level shares to two decimal places can introduce small differences from the raw counts.

\reportplot{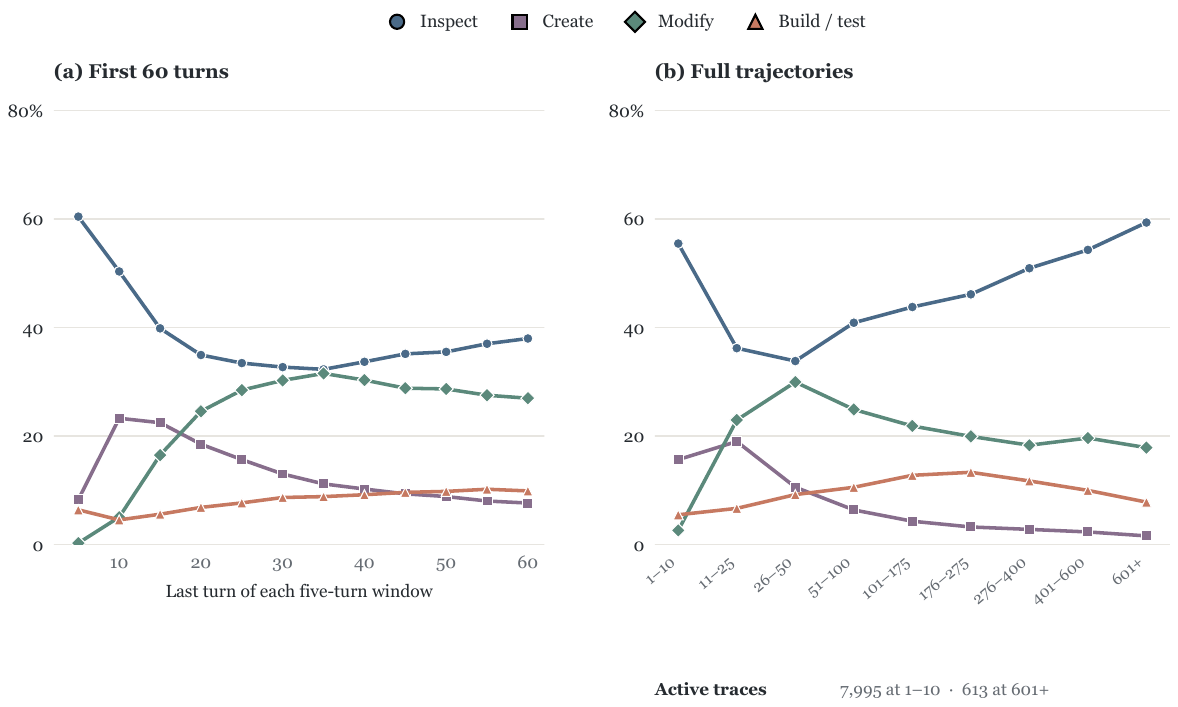}{Changes in the share of calls devoted to each activity.
Panel (a) uses five-turn windows.
Panel (b) uses progressively wider windows to show longer trajectories.
Inspection combines Read and Find.
The remaining categories are omitted.}

Inspection accounts for 60.4\% of calls in the first five turns, while modification accounts for only 0.2\%.
By turns 26 to 50, modification reaches 29.9\% and inspection falls to 33.8\% (Figure~\ref{fig:tool-timeline}).
In the 613 trajectories that extend beyond turn 600, inspection accounts for 59.4\% of calls after that point.

\reportplot{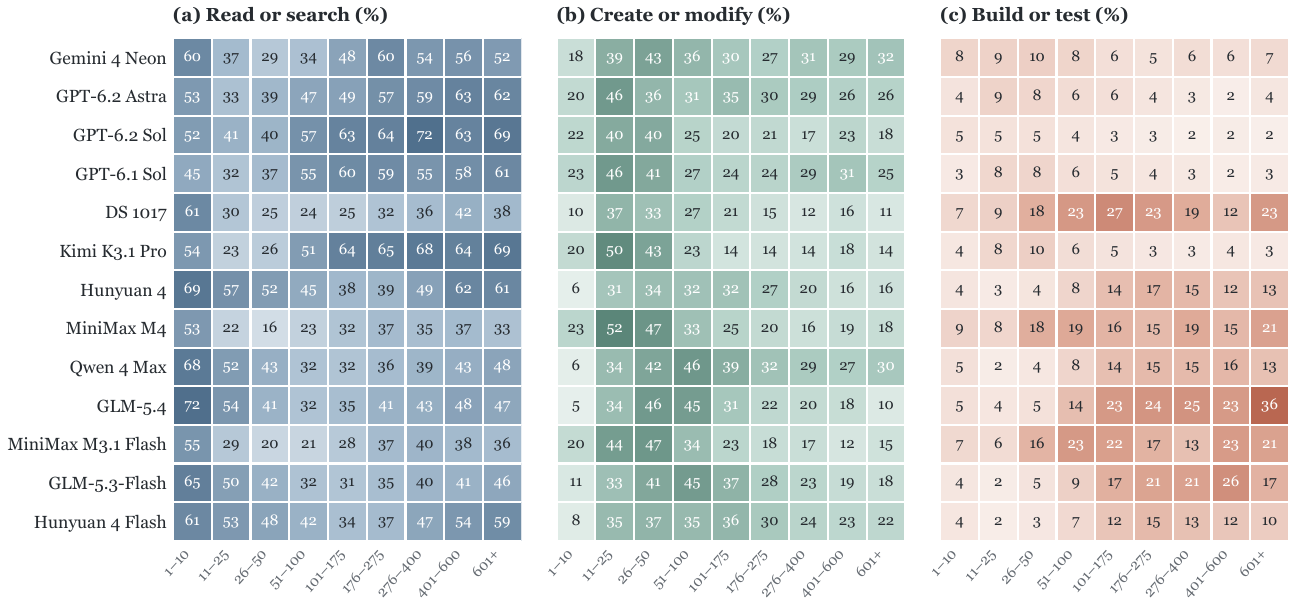}{Tool use by model and turn window.
Cells report the percentage of calls within a model and window.
Darker shading denotes a larger share within each panel.
The panels use separate color scales.}

\paragraph{When do agents test?}
The pooled trajectory conceals substantial differences across models.
Between turns 101 and 175, DeepSeek V4.1 Flash (1017) devotes 26.7\% of calls to builds and tests and GPT-6.2 Sol devotes about 3\% (Figure~\ref{fig:tool-windows}).
Over the same window, GPT-6.2 Sol uses roughly 63\% of its calls to inspect files, compared with 25\% for DeepSeek V4.1 Flash (1017).

\subsubsection{Tool Responses and Context Management}

The number of calls captures only part of the information returned to an agent.
We examine the share of context occupied by tool responses, the contribution of unusually long responses, and how often agents revisit files after the harness compresses their context.

\reportplot{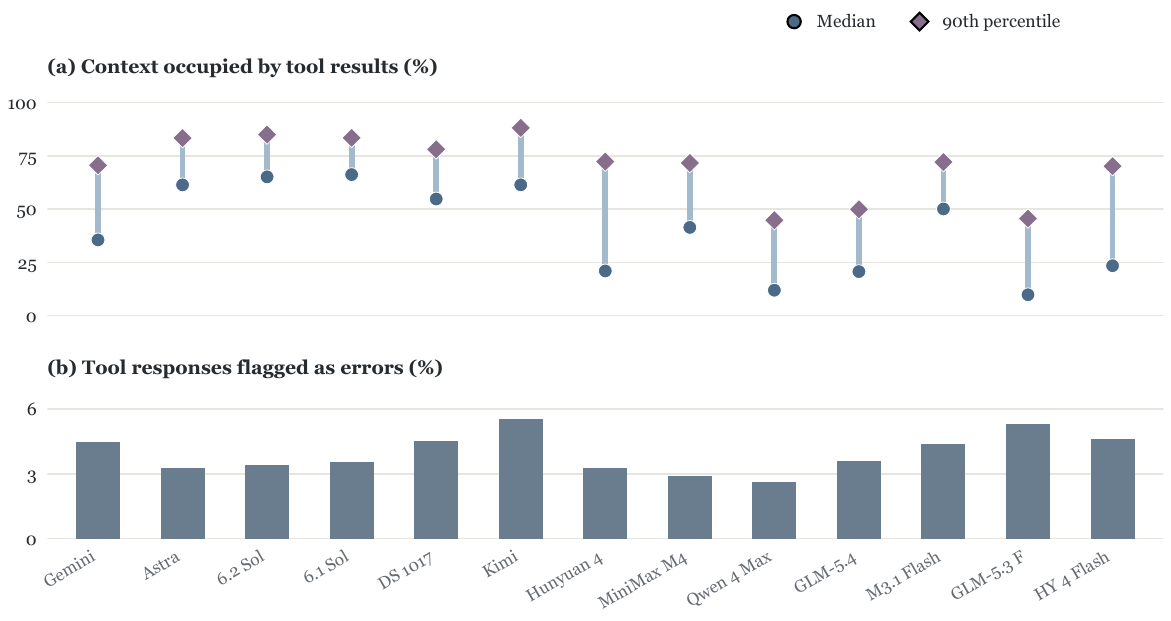}{Tool responses across recorded CC trajectories.
Panel (a) shows the median and 90th percentile of the context share attributable to tool responses.
Panel (b) shows the fraction of responses flagged as errors by the trace analyzer.}

For GPT-6.1 Sol, tool responses occupy 66.2\% of context in the median trajectory, compared with 9.8\% for GLM-5.3-Flash.
Even for the latter, the 90th percentile reaches 45.6\% (Figure~\ref{fig:tool-responses}).
Tool errors are intermediate events that an agent may correct before the evaluator runs.

\reportplot{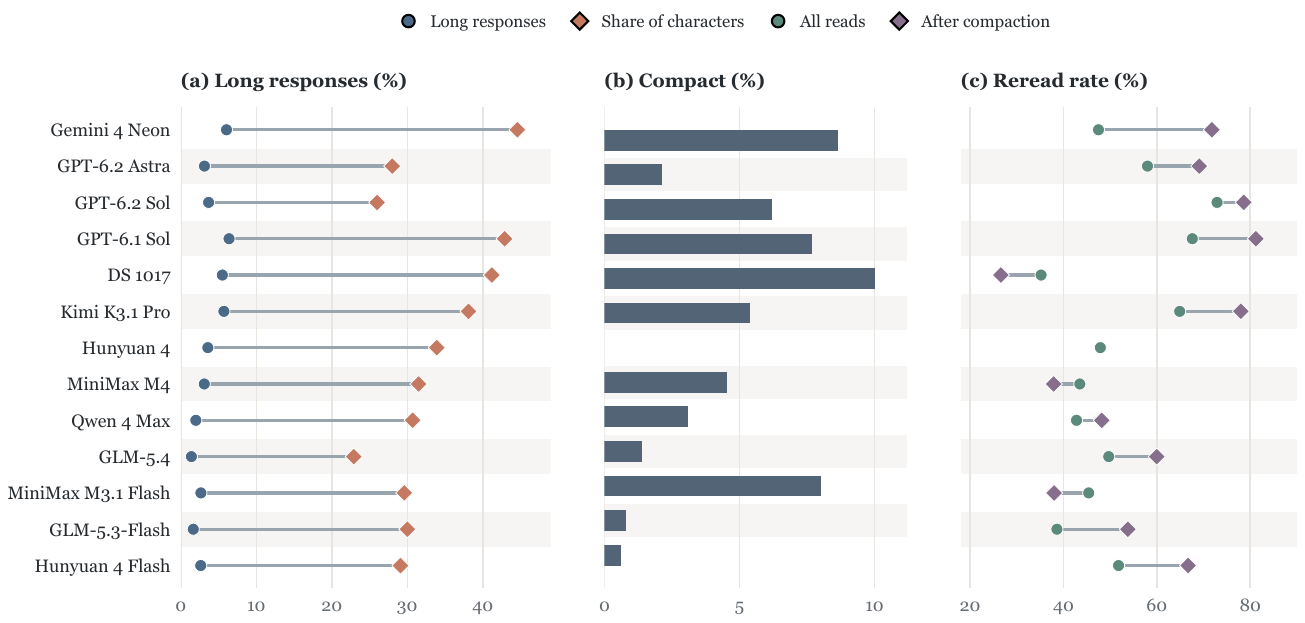}{Large tool responses and context compaction.
Panel (a) compares the frequency of responses above 10,000 characters with their share of all returned characters.
Panel (b) shows the share of traces with compaction.
Panel (c) compares the overall reread rate with the rate in the next 15 turns after compaction.}

\paragraph{Repeated file access.}
For Gemini, responses above 10,000 characters represent 6.0\% of tool responses and account for 44.6\% of returned characters (Figure~\ref{fig:context-use}).
Across models, 355 trajectories contain 539 compaction events.
Gemini's reread rate rises from 47.5\% overall to 71.8\% after compaction, while the rate for DeepSeek V4.1 Flash (1017) falls from 35.2\% to 26.6\%.
These windows select longer trajectories and can overlap.
Hunyuan 4 has no recorded compactions.

\subsection{Task Complexity Analysis}
\label{sec:complexity}

On two-round tasks, CC Pass@1 ranges from 23.1\% for Hunyuan 4 Flash to 53.4\% for Gemini.
No CC attempt passes every stage of a multi-round task.
We examine the 681 scored multi-round attempts to distinguish progress through a sequence of requirements from success at isolated stages.

\paragraph{How far do agents progress?}
Of the scored attempts, 56.2\% pass the first three stages, 21.3\% pass the first four, and 14.0\% pass the first seven (Figure~\ref{fig:stage-profile}).
All 95 attempts that complete the first seven stages come from the three Ripgrep subgraphs.

\paragraph{How stable are task verdicts across stages?}
For each of the 15 multi-round tasks, we omit one stage at a time from scoring and hold the remaining stage verdicts fixed.
Across all 183 omissions, the task verdict stays the same for every recorded Claude Code attempt.

\paragraph{How close do agents get to the removal request?}
Inspired by ProgramBench's distribution of test pass rates~\citep{yang2026programbench}, we measure the fraction of development stages passed consecutively from the start, excluding the final revision.
Of the 681 attempts, 394 (57.9\%) complete at least a quarter of these stages and 187 (27.5\%) complete at least half.
Every attempt encounters its first failure before completing three quarters of the development stages.

\paragraph{Passing a later stage after an earlier failure.}
Agents pass 2,093 individual stages, or 26.2\% of graded stages.
Summing the number of stages passed before the first failure in each trajectory accounts for 1,837 of those passes.
The remaining 256 passes (12.2\%) occur after an earlier failure, including 12 passes on the final stage.
All 12 occur on Ripgrep tasks.

\reportplot{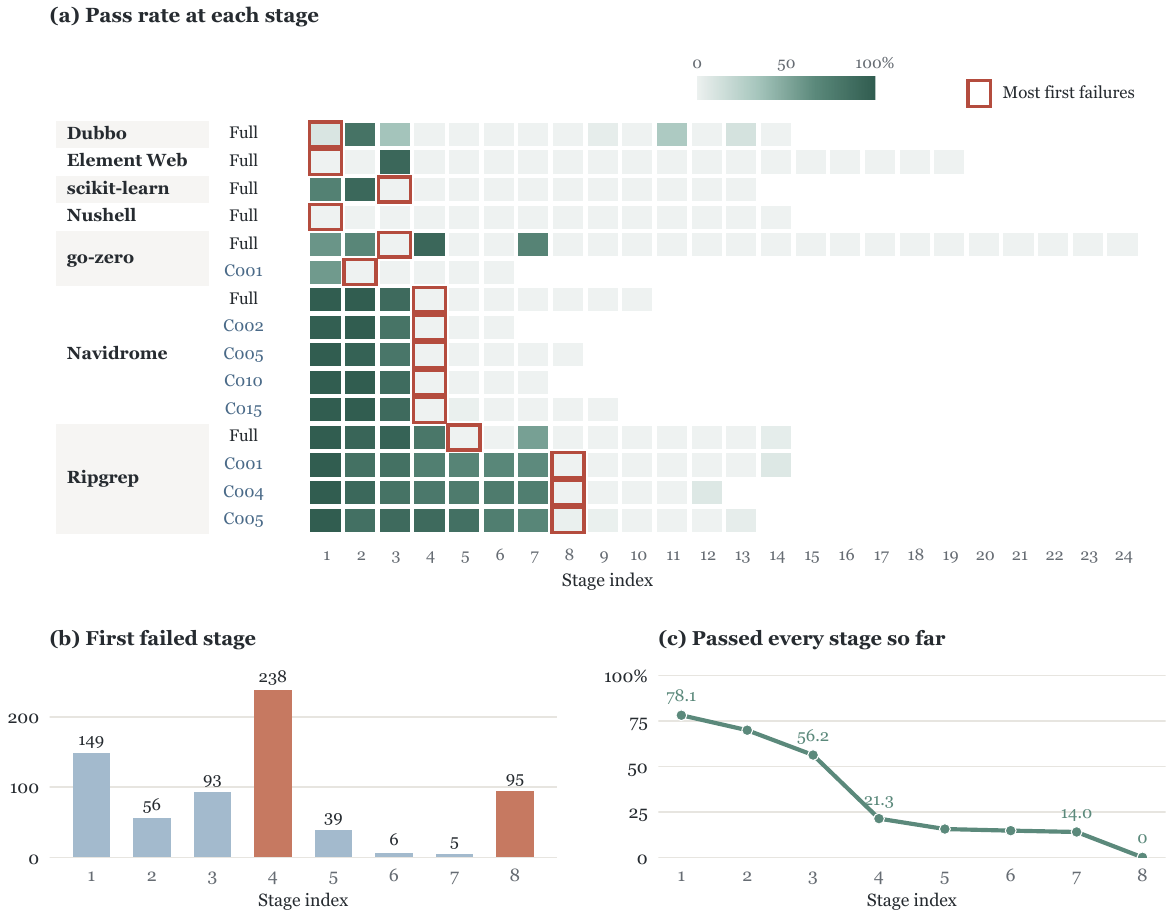}{Progress on the 15 multi-round tasks under CC.
Panel (a) gives stage pass rates among scored attempts and outlines the most common first failure.
\emph{Full} denotes the complete milestone graph, and labels such as C002 identify its subgraphs.
Panels (b) and (c) show first failures and the share of attempts passing every stage so far.}

\subsection{Error Analysis}
\label{sec:errors}

\reportplot{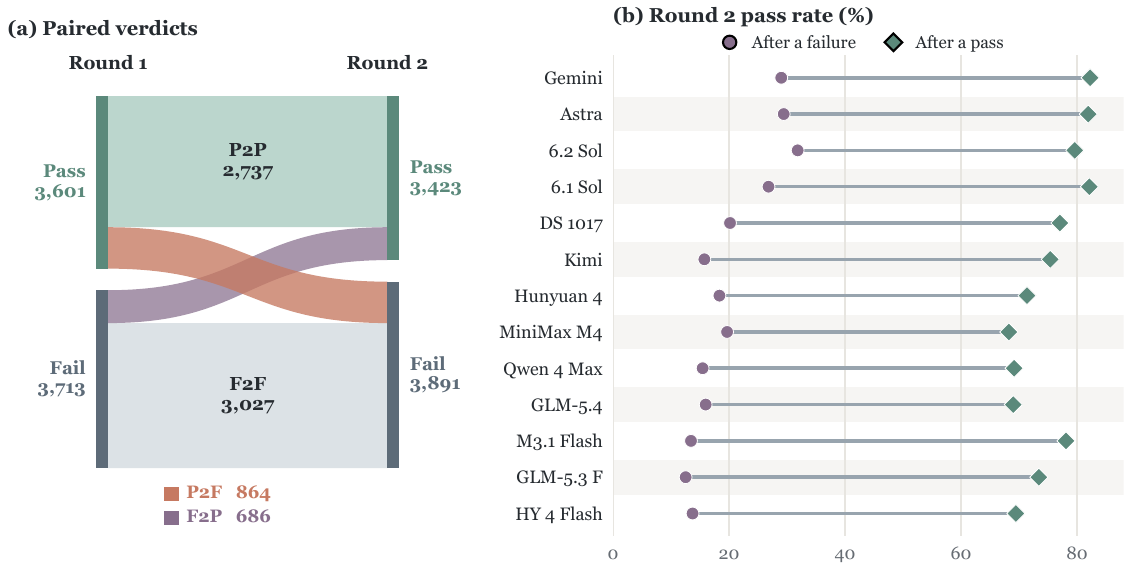}{Round transitions under Claude Code.
Ribbon widths count paired outcomes.
Panel (b) shows how often the revision passes given each initial verdict.}

\Needspace{7\baselineskip}
\paragraph{How often do agents fail the revision after passing the first round?}
Across the 145 two-round tasks, agents pass the initial request in 47.8\% of scheduled attempts and both requests in 36.3\% (Table~\ref{tab:transitions}).
Of the 3,601 recorded first-round successes, 864 fail the revision (24.0\%).
This conditional failure rate ranges from 17.8\% for Gemini to 31.8\% for MiniMax M4.

\begin{table}[!htbp]
\centering
\caption{Two-round outcomes under Claude Code (\%).
P and F denote pass and fail in round order.
Transitions require both verdicts.
R1 pass combines P2P and P2F.
The last column gives the revision failure rate after an initial pass.}
\label{tab:transitions}
\small
\setlength{\tabcolsep}{3pt}
\renewcommand{\arraystretch}{1.10}
\begin{tabularx}{\linewidth}{@{}l*{5}{>{\centering\arraybackslash}X}c@{}}
\toprule
\rowcolor{tablehead}
& \multicolumn{5}{c}{\textbf{Share of scheduled attempts}} & \textbf{Conditional} \\
\cmidrule(lr){2-6}\cmidrule(l){7-7}
\rowcolor{tablehead}
\textbf{Model} & \textbf{R1 pass} & \textbf{P2P} & \textbf{P2F} & \textbf{F2P} & \textbf{F2F} & $F_2 \mid P_1$ \\
\midrule
\modelname{gemini-color}{Gemini 4 Neon} & \best{65.0} & \best{53.4} & 11.6 & 8.4 & 20.7 & \best{17.8} \\
\rowcolor{rowalt}
\modelname{openai}{GPT-6.2 Astra} & 64.8 & 53.1 & 11.7 & 8.6 & 20.7 & 18.1 \\
\modelname{openai}{GPT-6.2 Sol} & 60.9 & 48.4 & 12.4 & 10.9 & 23.3 & 20.4 \\
\rowcolor{rowalt}
\modelname{openai}{GPT-6.1 Sol} & 58.8 & 48.3 & 10.5 & 9.7 & 26.4 & 17.9 \\
\modelname{deepseek-color}{DeepSeek V4.1 Flash (1017)} & 52.6 & 40.5 & 12.1 & 8.8 & 34.8 & 23.0 \\
\rowcolor{rowalt}
\modelname{kimi-color}{Kimi K3.1 Pro} & 46.9 & 35.3 & 11.6 & 7.8 & 41.6 & 24.6 \\
\modelname{hunyuan-color}{Hunyuan 4} & 46.4 & 33.1 & 13.3 & 9.8 & 43.8 & 28.6 \\
\rowcolor{rowalt}
\modelname{minimax-color}{MiniMax M4} & 47.8 & 32.6 & 15.2 & 9.7 & 39.5 & 31.8 \\
\modelname{qwen-color}{Qwen 4 Max} & 41.9 & 29.0 & 12.9 & 9.0 & 49.1 & 30.9 \\
\rowcolor{rowalt}
\modelname{zhipu-color}{GLM-5.4} & 39.5 & 27.2 & 12.2 & 9.7 & 50.9 & 31.0 \\
\modelname{minimax-color}{MiniMax M3.1 Flash} & 30.7 & 24.0 & 6.7 & 8.4 & 54.5 & 21.9 \\
\rowcolor{rowalt}
\modelname{zhipu-color}{GLM-5.3-Flash} & 32.4 & 23.8 & 8.6 & 8.4 & 59.1 & 26.6 \\
\modelname{hunyuan-color}{Hunyuan 4 Flash} & 33.3 & 23.1 & 10.2 & 9.1 & 57.6 & 30.6 \\
\midrule
\rowcolor{scorebg}
\textbf{Pooled} & \textbf{47.8} & \textbf{36.3} & \textbf{11.5} & \textbf{9.1} & \textbf{40.1} & \textbf{24.0} \\
\bottomrule
\end{tabularx}
\end{table}

Among paired attempts, the second round passes in 76.0\% of cases after a first-round success and 18.5\% after a first-round failure (Figure~\ref{fig:round-flows}).
The gap persists for every model.

MiniMax M4 passes the initial request more often than Kimi (47.8\% versus 46.9\%), yet Kimi passes both rounds more often (35.3\% versus 32.6\%).
P2F signals failure at the round level but can indicate successful removal for a historical probe (Section~\ref{sec:construction}).
Equation~\eqref{eq:joint-success} defines the separate checks for individual behaviors.

\paragraph{Which tasks resist revision even after the initial implementation succeeds?}
Across the 13 models, 17 two-round tasks have no successful CC attempt.
For 11 of these tasks, no attempt passes the initial request.
The other six include two removal-only tasks and four compound tasks with at least one initial success.

\reportplot{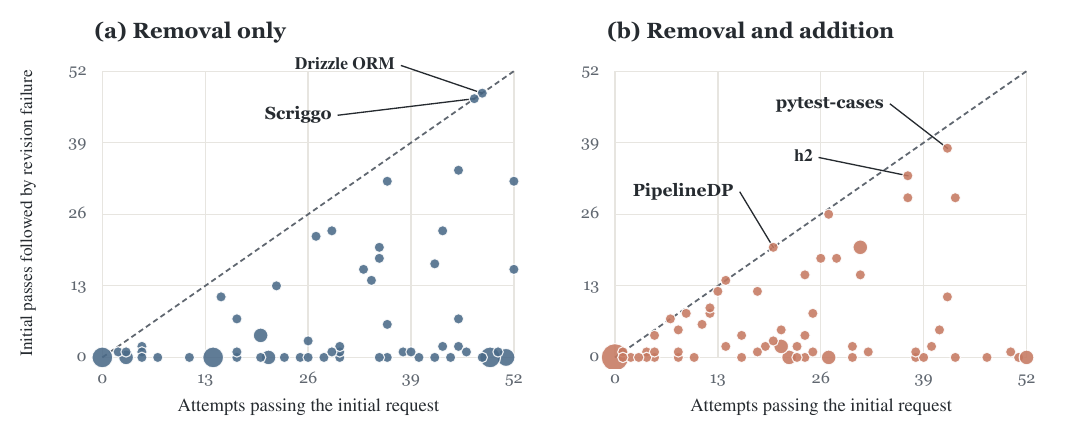}{Initial successes and subsequent revision failures across 13 models under Claude Code.
Each task contributes up to 52 attempts.
Marker area scales with the number of tasks at the same coordinates.
On the dashed line above the origin, every initial success ends in a failed revision.}

\paragraph{Selective removal.}
On Drizzle ORM, 48 attempts pass the initial request and all 48 fail the revision (Figure~\ref{fig:revision-bottlenecks}a).
The request retires typed window navigation while requiring the original functions to remain callable and reject formerly valid inputs.
Other window operations must continue to work.
On Scriggo, all 47 initial successes fail the revision, which prohibits method declarations with pointer receivers while retaining value receivers and ordinary pointer operations.
Together these two tasks account for 95 of the 435 revision failures following an initial success on removal-only tasks.

\paragraph{Removal with addition.}
On \texttt{pytest-cases}, only four of 42 initial successes survive the revision (Figure~\ref{fig:revision-bottlenecks}b).
The agent must add active-case introspection while restricting exception helpers to accept only exception types.
The revision requires both changes to pass together with the existing behavior checks.

\paragraph{Does first-round consistency matter?}
For each model and task, we count how many of the four attempts pass the initial request.
When all four pass the first round, the conditional revision failure rates are similar for removal-only and compound tasks (22.0\% and 23.0\%).
When one to three pass, the rates are 20.1\% and 34.7\%, respectively.

\Needspace{9\baselineskip}
\section{Related Work}
\label{sec:related-work}

\subsection{Repository-Level Software Engineering Benchmarks}

Repository-level evaluation has progressed from single-patch GitHub issue resolution in SWE-bench and agent-interface design in SWE-agent~\citep{jimenez2024swebench,yang2024sweagent} to human-validated subsets in SWE-bench Verified~\citep{openai2024sweverified}, multilingual repositories in Multi-SWE-bench~\citep{zan2025multiswebench}, and complex professional tasks in SWE-bench Pro and SWE-Lancer~\citep{deng2025swebenchpro,miserendino2025swelancer}.
DeepSWE evaluates long-horizon engineering tasks with behavioral tests~\citep{huang2026deepswe}, and E2E-SWE evaluates repository construction from scratch~\citep{ding2026e2eswe}.
SWEeper-Bench asks agents to discover and repair bugs through interaction with web applications~\citep{yao2026sweeper}.
FrontierCode combines executable tests with maintainer rubrics to assess merge readiness~\citep{lu2026frontiercode}.
These benchmarks evaluate a fixed objective within an episode.
In SWE-Unship, a subsequent request withdraws part of the functionality the agent has implemented.

\subsection{Evolving Requirements and Multi-Round Development}

Recent multi-turn benchmarks evaluate coding agents across changing specifications.
SWE-Milestone organizes release histories into dependency-ordered milestones~\citep{deng2026swemilestone}.
For example, scikit-learn milestone M12.5 adds validation options and removes support for \texttt{metric=None} in \texttt{FeatureAgglomeration}.
EvoCode-Bench evaluates cumulative multi-turn iterations, including rounds that replace obsolete manifest fields alongside new commands~\citep{shen2026evocodebench}, while SWE-Shift injects mid-trajectory requirement shifts from saved states to test adaptation and preservation~\citep{huang2026sweshift}.
While these benchmarks incorporate evolving histories and occasional compound updates, their verifiers evaluate post-round test states.
SWE-Unship makes selective feature removal an explicit requirement in every task and pairs it with a distinct addition in 89 tasks.

\subsection{Code Deletion, API Evolution, and Test Oracles}

Empirical studies of API evolution show that refactoring and breaking interface changes frequently disrupt downstream callers when shared abstractions shift~\citep{dig2006apievolution,xavier2017breakingchanges}.
In LLM code editing, CanItDelete studies deletion avoidance through file-level structural metrics~\citep{ebrahimi2026deletion}, and RepoClean evaluates removal of reintroduced dead code via functional recovery and regression checks~\citep{yuan2026repoclean}.
On the verification side, automated task synthesis in SWE-smith mutates repositories to break existing tests~\citep{yang2025swesmith}, regression testing research selects and prioritizes suites to guard unchanged behavior~\citep{rothermel1997regression,yoo2012regression}, and test-oracle design formalizes how assertions align with intended public specifications~\citep{barr2015oracle}.
SWE-Unship unites these threads by testing intentional feature retirement, pairing oracle-aligned rejection checks with explicit pass-to-fail and pass-to-pass verification across shared repository interfaces.

\Needspace{12\baselineskip}
\section{Conclusion}
\label{sec:conclusion}

SWE-Unship tests whether coding agents can remove a requested behavior while preserving the rest of a working system.
The final request either retires a specified feature alone or combines its removal with the introduction of a new capability.
Under Claude Code, Gemini 4 Neon solves 98 of 160 tasks in four attempts.
Across 13 models under Claude Code, two-round Pass@1 averages 43.2\% for removal alone and 29.7\% for joint removal and addition.
On two removal-only tasks, agents pass the initial request 95 times in total but never complete the revision.
On longer tasks, 12.2\% of individual stage passes occur after an earlier failure.

The harness also affects which model ranks higher.
Kimi K3.1 Pro leads MiniMax M4 under Claude Code and trails it under Codex.
For DeepSeek V4.1 Flash (1017), Claude Code solves the most distinct tasks, while DeepSeek-Harness solves the most tasks on all four attempts.
Of the 95 matched tasks, 34 are solved by some but not all six harnesses.

\Needspace{12\baselineskip}
\section*{Contributors}

\begingroup
\newcommand{\affilnum}[1]{\textsuperscript{#1}}
\newcommand{\coremark}{\ensuremath{\ast}}
\newcommand{\leadmark}{\ensuremath{\nearrow}}
\raggedright
Leqi~Zheng\affilnum{1\coremark}, Fang~Niu\affilnum{1\coremark},
Yichen~Gong\affilnum{2\coremark}, Siyu~Lin\affilnum{3\coremark},
Gan~Luo\affilnum{4}, Xiaomeng~Hu\affilnum{5},\\[2pt]
Jiajun~Zhang\affilnum{6}, Yue~Chen\affilnum{3},
Tong~Zhang\affilnum{7}, Jiwei~Tang\affilnum{1},
Songyuanyi~Lu\affilnum{8}, and Zeyu~Zheng\affilnum{9\leadmark}\par
\smallskip
\small
\affilnum{\coremark}\ Core Contributor\qquad
\affilnum{\leadmark}\ Corresponding Tech Leader\par

\renewcommand{\thefootnote}{}
\footnotetext[0]{%
  \begin{tabular}[t]{@{}ll@{}}
    \affilnum{1}\,Tsinghua University & \affilnum{6}\,University of Science and Technology of China \\
    \affilnum{2}\,National University of Singapore & \affilnum{7}\,Zhejiang University \\
    \affilnum{3}\,Peking University & \affilnum{8}\,The University of Hong Kong \\
    \affilnum{4}\,Stanford University & \affilnum{9}\,University of California, Berkeley \\
    \affilnum{5}\,The Chinese University of Hong Kong &
  \end{tabular}%
}
\endgroup

\renewcommand{\bibfont}{\small}
\setlength{\bibsep}{3pt plus 1pt}
\bibliography{custom}
\bibliographystyle{unsrtnat}
\end{document}